\documentclass[floatfix,%
 reprint,
 superscriptaddress,
 amsmath,amssymb,
 aps,
 prl,
]{revtex4-2}

\usepackage{float}
\usepackage{graphicx}% Include figure files
\usepackage{dcolumn}% Align table columns on decimal point
\usepackage{bm}% bold math
\usepackage{pdfpages}
\makeatletter
\AtBeginDocument{\let\LS@rot\@undefined}
\makeatother
\usepackage{xcolor}
\usepackage[
    colorlinks,
    linkcolor={blue!80!black},
    citecolor={blue!80!black},
    urlcolor={blue!80!black}
]{hyperref}
\usepackage[capitalise]{cleveref}% must be loaded after hyperref

\begin{document}

\preprint{APS/123-QED}
%\title{Mapping the monolayer WSe$_2$ chemical potential: interplay of interaction and disorder}
\title{Interplay of Interactions and Disorder in the Chemical Potential of Monolayer WSe$_2$}

\author{Taeran Lee}
\affiliation{
  Microelectronics Research Center, Department of Electrical and Computer Engineering, The University of Texas at Austin, Austin, TX 78758, USA
}

\author{Lorenzo Cavicchi}
\affiliation{
  Scuola Normale Superiore, I-56126 Pisa, Italy
}

\author{Yimeng Wang}
\affiliation{
  Microelectronics Research Center, Department of Electrical and Computer Engineering, The University of Texas at Austin, Austin, TX 78758, USA
}

\author{Kristopher Hatch}
\affiliation{
  Microelectronics Research Center, Department of Electrical and Computer Engineering, The University of Texas at Austin, Austin, TX 78758, USA
}

\author{Keiji Ueno}
\affiliation{
Department of Chemistry, Graduate School of Science and Engineering, Saitama University, Saitama 338-8570, Japan
}

\author{Kenji Watanabe}
\affiliation{
  Research Center for Functional Materials, National Institute of Materials Science, 1-1 Namiki Tsukuba, Ibaraki 305-0044, Japan
}

\author{Takashi Taniguchi}
\affiliation{
  International Center for Materials Nanoarchitectonics, National Institute of Materials Science, 1-1 Namiki Tsukuba, Ibaraki 305-0044, Japan
}

\author{Allan H. MacDonald}
\affiliation{
Department of Physics, The University of Texas at Austin, Austin, Texas 78712, USA
}

\author{Marco Polini}
\affiliation{
Dipartimento di Fisica dell'Universit\`a di Pisa, Largo Bruno Pontecorvo 3, I-56127 Pisa, Italy}

\author{Emanuel Tutuc}
\email[Corresponding Author: ]{etutuc@mail.utexas.edu}
\affiliation{
  Microelectronics Research Center, Department of Electrical and Computer Engineering, The University of Texas at Austin, Austin, TX 78758, USA
}

\date{\today}% It is always \today, today,

\begin{abstract}

We report a direct measurement of the chemical potential of monolayer WSe$_2$ as a function of carrier density across both valence and conduction bands, using a double layer consisting of independently contacted WSe$_2$ and graphene, with the latter serving as a resistively detected Kelvin probe. The density dependence of the chemical potential reveals negative compressibility as a result of interactions above a band-dependent threshold density. Below a density of 10$^{11}$ cm$^{-2}$ for holes and 10$^{12}$ cm$^{-2}$ for electrons, the chemical potential shows a downturn with density, which we attribute to disorder-induced density variations. Theoretical calculations that consider the interplay of interaction and disorder quantitatively capture the chemical potential density dependence for both bands.      

\end{abstract}

\maketitle

%% Introduction
Quantum thermodynamic measurements of an electron system chemical potential ($\mu$) vs density ($n$) can offer unique insight into the band structure, electron-electron interactions and disorder of two-dimensional (2D) electron systems. Previous work in confined 2D electron systems in GaAs or Si, magneto-capacitance \cite{smith1985direct,kravchenko1990evidence}  and electric field penetration measurements in double layers \cite{Eisenstein1992PRL, eisenstein1994compressibility} revealed the 
thermodynamic density of states, gaps at fractional quantum Hall states, and negative compressibility as a result of electron-electron interaction. In graphene, capacitance \cite{ponomarenko2010density, yu2013interaction}, scanning single-electron transistor (SET) \cite{martin2008observation}, and graphene Kelvin probe~\cite{SYKIM2012PRL, lee2014chemical} measurements revealed the interaction-renormalized energy-momentum dispersion, electron-hole puddles, and broken-symmetry quantum Hall states. In transition-metal dichalcogenides (TMDs) capacitance and SET measurements probed the Landau level structure, interaction enhanced Zeeman splitting and fractional quantum Hall states in monolayer WSe$_2$ \cite{gustafsson2018Nature, Shi2020Fractional, Foutty2024Landau}.
In WS$_2$/WSe$_2$ moir\'e superlattices, optically detected impedance \cite{regan2020mott} and microwave impedance microscopy \cite{Huang2025Meas} measurements revealed gaps at filling factors 1, ${1/3}$ and ${2/3}$ per moir\'e unit cell in the valence band. However, the full mapping of $\mu$ vs $n$ for a gapped 2D semiconductor presented 
in this paper, which probes the competition between interactions and disorder, has been missing. 

Capacitance and SET measurements sense the inverse compressibility  $\partial\mu/\partial n$ by modulating the 2D layer at finite frequency, making it challenging to access the low-density regime where the 2D system is highly insulating in transport. In addition, Ohmic contacts to semiconductors are largely unipolar which restrict thermodynamic studies to a single band. Here, using a double layer heterostructure consisting of independently contacted monolayer WSe$_2$ and graphene, we investigate the $\mu$ vs $n$ dependence in monolayer WSe$_2$ over a wide doping range across both valence and conduction bands. The data reveal a pronounced negative compressibility for holes, that remains present up to the highest doping density of $-7\times10^{12}$~cm$^{-2}$. Below a threshold density of 10$^{11}$ cm$^{-2}$ for holes and 10$^{12}$ cm$^{-2}$ for electrons, the compressibility becomes positive, which we attribute to disorder-induced density variations \cite{dultz2000thermodynamic, ilani2000unexpected, shi_2002, Fogler2004Screening}. We present a theoretical framework that quantitatively captures the $\mu$ vs $n$ dependence for both bands.

\begin{figure}[ht]
\center\includegraphics[width=0.4825\textwidth]{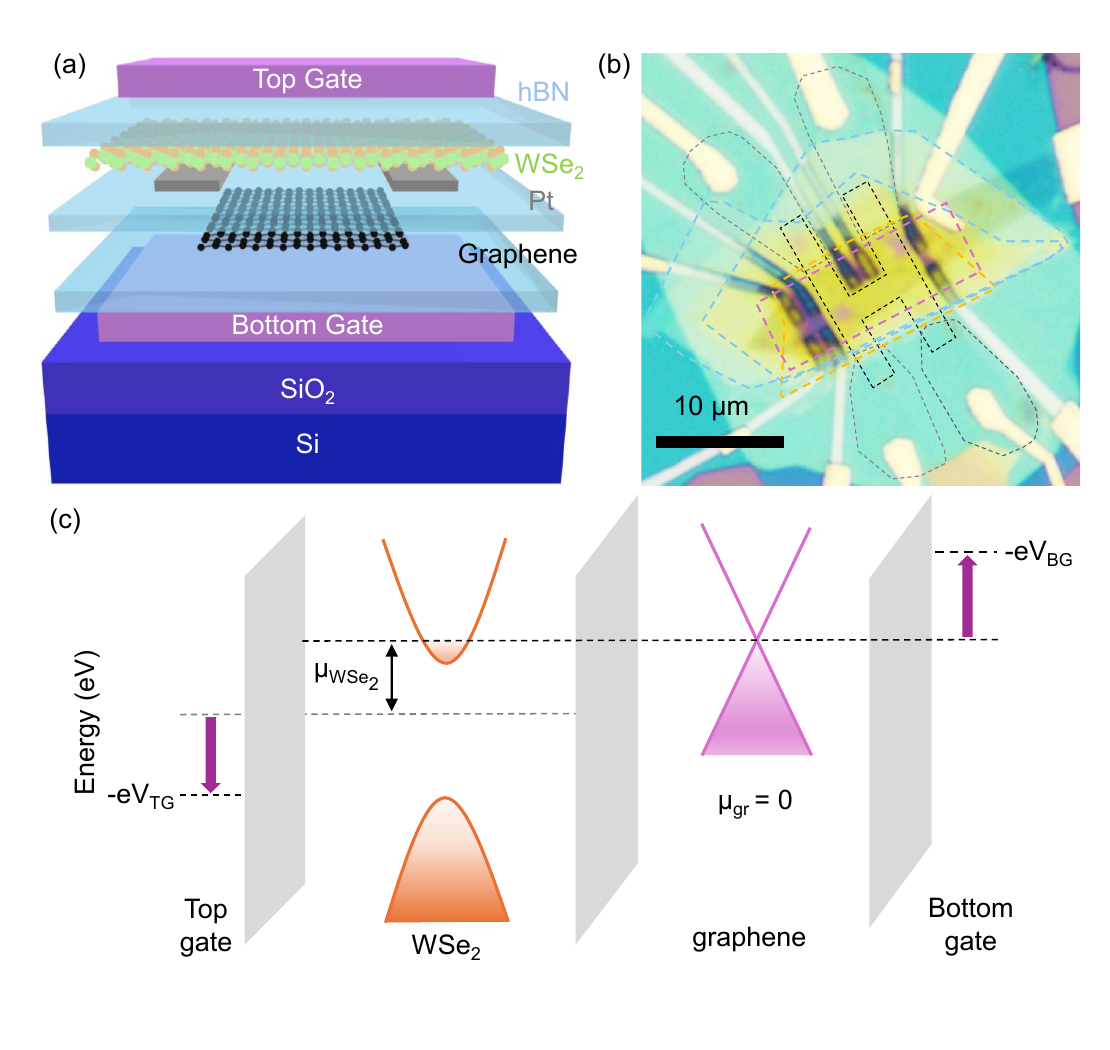}
\caption{\label{fig:fig1}(a) Schematic of double-layer device consisting of WSe$_2$ and graphene separated by an hBN dielectric, with graphite top and bottom gates. Each layer is independently contacted. (b) Optical micrograph of the device. (c) Energy band diagram of the dual-gated double heterostructure, when graphene is at charge neutrality.} 
\end{figure}

\Cref{fig:fig1}(a) shows a schematic of the double-layer devices used in this study. The devices consist of independently contacted monolayer WSe$_2$ and graphene separated by a hexagonal boron nitride (hBN) dielectric. Platinum bottom contacts to WSe$_2$~\cite{movva2015high} and graphite contacts to graphene \cite{wang2022bulk} enable four-terminal resistance measurements for both layers. In this device design, graphene serves as a resistively detected Kelvin probe of the WSe$_2$ chemical potential~\cite{SYKIM2012PRL, lee2014chemical}. The heterostructures are encapsulated by additional hBN dielectrics, with top and bottom graphite gates. The top ($V_\mathrm{TG}$) and bottom ($V_\mathrm{BG}$) gate voltages control the carrier densities in both WSe$_2$ and graphene layers. Two devices, labeled $\#$1 and $\#$2, were investigated in this study. \Cref{fig:fig1}(b) shows an optical micrograph of device~$\#$1~\cite{SM}.

\begin{figure*} [ht]
\center\includegraphics[width=0.96\textwidth]{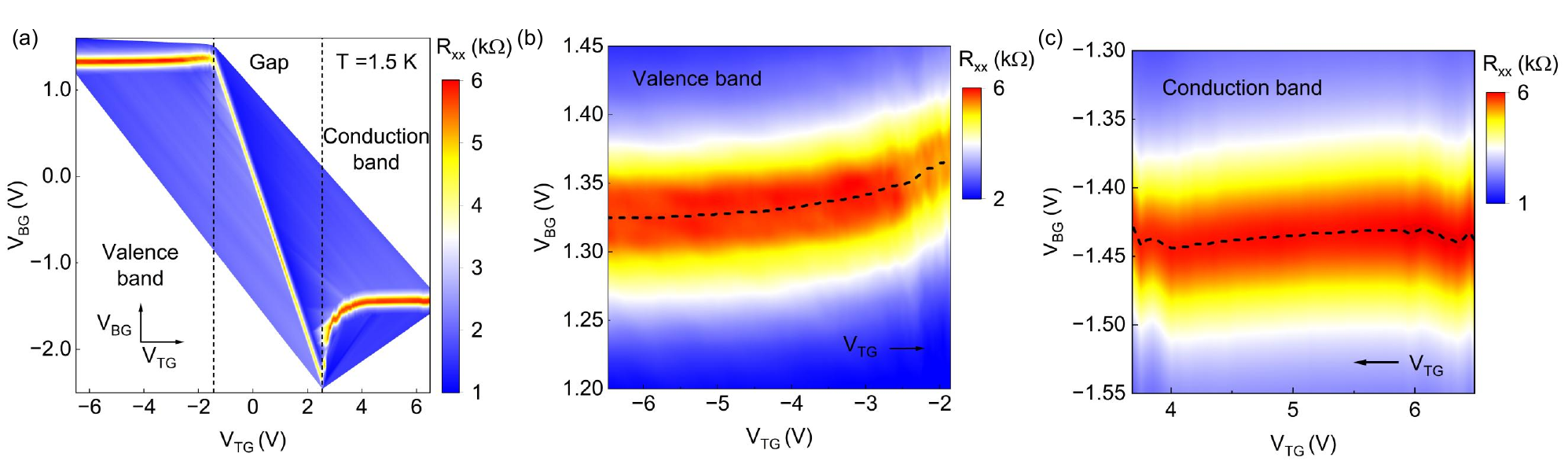}
\caption{\label{fig:fig2} (a) Contour plot of $R_{\mathrm{xx}}$ vs $V_{\mathrm{TG}}$ and $V_{\mathrm{BG}}$ measured at $T=1.5$~K. Black arrows indicate the $V_{\mathrm{TG}}$ and $V_{\mathrm{BG}}$ sweep directions; vertical dashed lines separate the valence-band, gap, and conduction-band regimes. (b), (c) Magnified contour plots in the valence band (b) and the conduction band (c). Arrows indicate the $V_{\mathrm{TG}}$ sweep direction, and black dashed curves mark the extracted graphene CNP.}
\end{figure*}

\Cref{fig:fig1}(c) shows an energy band diagram of the WSe$_2$-graphene heterostructure with top and bottom gates. Both layers are electrically grounded during the measurements, which aligns their Fermi levels. Changes in the chemical potential of WSe$_2$ are therefore traced by changes in its electrostatic potential, which is coupled capacitively to the graphene layer. As $V_\mathrm{TG}$ varies, we track the $V_\mathrm{BG}$ required to keep graphene at its charge neutrality point (CNP), where $n_\mathrm{gr}=0$ and $\mu_\mathrm{gr}=0$. Along the graphene CNP trajectory, the electrostatic relations yield the WSe$_2$ chemical potential and the net induced carrier density as 

\begin{equation}
\mu=-eV_\mathrm{BG} \frac{C_\mathrm{BG}}{C_\mathrm{IL}}
\label{Mu_WSE2}
\end{equation}

\begin{equation}
en=C_\mathrm{TG}V_\mathrm{TG}+C_\mathrm{BG}V_\mathrm{BG}-\mu \frac {C_\mathrm{TG}}{e}
\label{n_WSE2}
\end{equation}
where $e$ is the elementary charge, $C_{\mathrm{TG}}$ ($C_{\mathrm{BG}}$) is the top (bottom) gate capacitance, and $C_{\mathrm{IL}}$ is the interlayer capacitance, all per unit area. We note that $\mu$ and $n$ are positive (negative) for electron (hole) doping. The details of the double-layer electrostatics and capacitance determination are provided in the Supplemental Material~\cite{SM}.

\begin{figure}
\includegraphics[width=0.4825\textwidth]{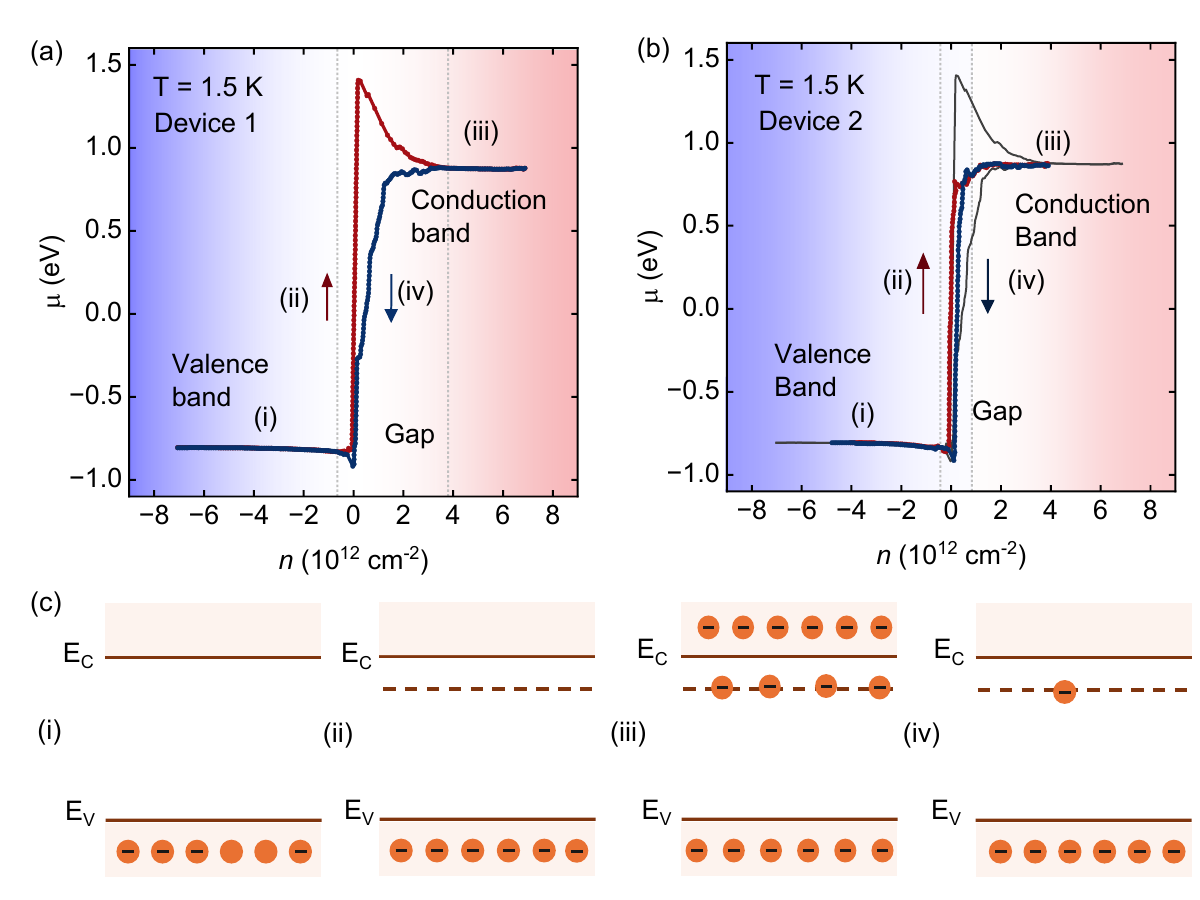}
\caption{\label{fig:fig3}(a), (b) $\mu$ vs $n$ at $T=1.5$ K measured in device~$\#$1 (a) and device~$\#$2 (b), across the valence band, band gap, and conduction band. The red (blue) curve represents the forward (backward) $V_{\mathrm{TG}}$ sweep direction. The vertical gray dashed lines mark the boundaries of the hysteretic regions. The thin gray lines in (b) represent device~$\#$1 data in (a) for comparison. Labels (\romannumeral 1)--(\romannumeral 4) mark the regimes illustrated in panel (c). (c) Carrier filling sequence schematic in a $V_{\mathrm{TG}}$ sweep, with the chemical potential (i) below the valence band maximum, (ii) in the gap, (iii) above the conduction band minimum, and (iv) in the gap during the backward sweep. $E_\mathrm{C}$ and $E_\mathrm{V}$ are the conduction and valence band edges, the dashed lines denote in-gap localized states, and filled circles denote electrons.}
\end{figure}

\Cref{fig:fig2}(a) shows the longitudinal resistance ($R_{\mathrm{xx}}$) of graphene as a function of $V_{\mathrm{TG}}$ and $V_{\mathrm{BG}}$ at $T=1.5$ K, with $V_{\mathrm{TG}}$ swept from $-6.5$ to $6.5$ V. The resistance maximum represents the graphene CNP, which reflects the changes in the WSe$_2$ chemical potential. According to \cref{Mu_WSE2}, $\mu$ is proportional to $-V_\mathrm{BG}$ along the graphene CNP; increasing $V_\mathrm{BG}$ therefore corresponds to decreasing $\mu$. We identify three regimes in the gate-voltage map corresponding to the chemical potential located in the valence band ($-6.5 \leq V_{\mathrm{TG}} < -1.4$ V), the band gap ($-1.4 \leq V_{\mathrm{TG}} \leq 2.5$ V), and the conduction band ($2.5 < V_{\mathrm{TG}} \leq 6.5$ V). \Cref{fig:fig2}(b)  and \labelcref{fig:fig2}(c) show the contour plots of $R_{\mathrm{xx}}$ vs $V_{\mathrm{TG}}$ and $V_{\mathrm{BG}}$ focused on the valence and conduction bands, respectively. In each plot, $V_{\mathrm{TG}}$ is swept from high to low carrier density. The black dashed lines show the graphene CNP dependence on $V_{\mathrm{TG}}$ and $V_{\mathrm{BG}}$. In the valence band, the CNP shifts downward monotonically with increasing hole density, corresponding to an increase in $\mu$ with decreasing $n$. Remarkably, despite a very large contact resistance ($> 1 \mathrm{G}\Omega$) between the Pt electrodes and electrons in WSe$_2$, the measurements accurately capture the CNP dependence on $V_{\mathrm{TG}}$ and $V_{\mathrm{TG}}$, and consequently the WSe$_2$ chemical potential in the conduction band.  
These observations provide the basis for the $\mu$ vs $n$ analysis presented in \cref{fig:fig3}.

Using \cref{Mu_WSE2,n_WSE2}, we convert the graphene CNP trajectories into $\mu$ vs $n$. \Cref{fig:fig3}(a) and \labelcref{fig:fig3}(b) show $\mu$ vs $n$ for device~$\#$1 and device~$\#$2, respectively. The red (blue) curve corresponds to the increasing (decreasing) $V_{\mathrm{TG}}$ sweep direction. The data reveal several noteworthy features. First, $\mu$ decreases with increasing $n$ when carriers populate the valence or conduction bands. The corresponding negative compressibility indicates that electron interaction and not kinetic energy dominates the chemical potential. Second, close to $n=0$ the extracted chemical potential shows a dependence on the $V_{\mathrm{TG}}$ sweep direction, with the $\mu$ value being higher (lower) when the band is populated (depopulated) with (of) carriers. We note that the $V_{\mathrm{TG}}$ or density sweep direction dependence does not stem from gate hysteresis. Indeed, at a fixed $V_{\mathrm{TG}}$ the graphene layer $R_{\mathrm{xx}}$ vs $V_{\mathrm{BG}}$ data does not depend on the $V_{\mathrm{BG}}$ sweep direction, and therefore the graphene layer CNP can unambiguously be converted into a $\mu$ value. This suggests that the electron system state at low densities is not the same when populating or depopulating a band. A comparison of \Cref{fig:fig3}(a) and \labelcref{fig:fig3}(b) shows that the apparent hysteresis in the $\mu$ vs $n$ data near $n=0$ is device dependent, and substantially smaller in device~$\#$2. The $\mu$ vs $n$ data for the two devices agree closely in the regions where opposite sweep directions converge, marked by gray dashed lines.        

To explain the dependence on the $V_{\mathrm{TG}}$ sweep history, we 
recognize the presence of both localized and extended states in WSe$_2$. Defects such as chalcogen vacancies or interstitials can introduce localized states within the band gap~\cite{guo2015chalcogen, khalid2024deep, qiu2022first}, which become negatively charged when the Fermi level exceeds the point defect energy. \Cref{fig:fig3}(c) illustrates the carrier filling sequence for the regimes labeled in \namecrefs{fig:fig3}~\labelcref{fig:fig3}(a) and \labelcref{fig:fig3}(b). For large negative $V_{\mathrm{TG}}$ values the WSe$_2$ monolayer is hole-doped [regime~(\romannumeral 1)]. Increasing $V_{\mathrm{TG}}$ fills the valence band states and reduces the hole density. In regime~(\romannumeral 2) the chemical potential lies within the gap, with the valence band filled while the localized states remain unoccupied. Localized (defect) states can be populated only if an extended state connects it with a reservoir, i.e. the Pt electrodes. At a finite and positive $V_{\mathrm{TG}}$ the Pt electrodes start populating the WSe$_2$ with electrons, filling both extended and localized states [regime~(\romannumeral 3)]. This specific $V_{\mathrm{TG}}$ value is device-dependent, and accounts for the rise of the apparent $\mu$ value above the conduction band edge at low density in forward sweep. During the downward sweep [regime~(\romannumeral 4)], electrons in the conduction band are depleted, while some electrons remain trapped in the localized states. Electron trapping by localized states may account for the small fluctuations observed in $\mu$ vs $n$ data at low density when the conduction band is depopulated. Because device~$\#$2 has a considerably smaller hysteresis in the $\mu$ vs $n$ dependence compared to device~$\#$1, and the $\mu$ vs $n$ for both devices are in closer agreement when $n$ is reduced for a given band, we assess that the measured $\mu$ values more accurately probe the equilibrium ground state when a band is depopulated. For subsequent analysis we focus on these regimes.    

To describe the chemical potential of the extended states when a band is depopulated, we use an effective density functional theory (DFT) approach, within the local density approximation (LDA)~\cite{GiulianiVignale}. The 2D carrier gas, either holes with effective mass $m^* = 0.46\,m_{\rm e}$ ~\cite{fallahazad2016shubnikov}, or electrons with $m^* = 0.35\,m_{\rm e}$ ~\cite{chang2014ballistic}, with $m_{\rm e}$ the bare electron mass, is described by an orbital-free density functional~\cite{shi_2002,tanatar_2007}. The functional is written in terms of the effective Rydberg ${\rm Ry}^*\equiv m^* e^4/(2\bar{\epsilon}^2\hbar^2)$ and the effective Bohr radius $a_{\rm B}^* = \hbar^2\bar{\epsilon}/(m^*e^2)$ with $\bar{\epsilon}$ the static dielectric constant of the environment:
\begin{align}\label{eqn:energy_functional}
E[n_{\rm ex}]&={\rm Ry}^*a_{\rm B}^{*2} \int  d^2\bm r\Big[\pi n_{\rm ex}^2
+\lambda\frac{|\bm\nabla n_{\rm ex}|^2}{n_{\rm ex}}\Big]\nonumber\\
&\quad +{\rm Ry}^* \int  d^2\bm r\,n_{\rm ex}\,\varepsilon_{xc}(r_s)
+\int  d^2\bm r\,n_{\rm ex}V_{\rm dis}\nonumber\\
&\quad+{\rm Ry}^*a_{\rm B}^* \int  \int d^2\bm r\,d^2\bm r'
\frac{\delta n_{\rm ex}(\bm r)\,\delta n_{\rm ex}(\bm r')}{|\bm r-\bm r'|}.
\end{align}
Here, $r_s\equiv 1/(a_{\rm B}^*\sqrt{\pi n_{\rm ex}})$ is a suitable dimensionless parameter, which is often dubbed the Wigner-Seitz density parameter~\cite{GiulianiVignale}. The density $n_{\rm ex}(\bm r)$ describes the extended states (mobile carriers) in the system, and $\delta n_{\rm ex}(\bm r)=n_{\rm ex}(\bm r)-\bar n_{\rm ex}$ is measured from its mean,~i.e. the Hartree term includes a uniform neutralizing background.
In Eq.~\eqref{eqn:energy_functional} the kinetic term is treated within Thomas-Fermi plus von Weizs\"{a}cker approximation~\cite{wang_1995} with $\lambda = \frac{1}{4}$. Exchange and correlation enter through the energy per particle $\varepsilon_{\rm xc}=\varepsilon_{\rm x}+\varepsilon_{\rm c}$ of the uniform 2D gas (in units of Ry$^*$), with the exact exchange $\varepsilon_{\rm x}=-8\sqrt2/(3\pi r_s)$, $r_s\equiv1/\sqrt{\pi n_{\rm ex}}$, and the correlation energy parameterized from quantum Monte Carlo calculations~\cite{attaccalite2002} (see also the SM~\cite{SM}). 
The energy functional in Eq.~\eqref{eqn:energy_functional} contains also the disorder potential $V_{\rm dis}$. We consider disorder coming from point charges $Ze$ in a plane at a distance $d = 0.35~{\rm nm}$ from the 2D carrier gas plane at random positions $\bm r_i$, with total density $n_{\rm imp}$ 
\begin{equation}
    V_{\rm dis}(\bm r)={\rm Ry}^*a_{\rm B}^*\sum_i\frac{2qZ}{\sqrt{|\bm r-\bm r_i|^2+d^2}}~,
\end{equation}
where $qe$ is the carrier charge. $qZ =-1$ gives attractive wells and $qZ=+1$ repulsive centers. These impurities mimic the localized states induced by defects such as chalcogen vacancies. 
%{\color{blue} in the Supplemental Material we present further numerical results obtained by considering correlated disorder~\cite{SM}.}

The energy functional $E[n_{\rm ex}]$ is minimized with the constraint of fixed number of carriers $N = \int d^2\bm r\, n_{\rm ex}(\bm r)$ in a periodic box of length $L=256~ a_{\rm B}^*$. The Hartree term uses the exact periodic kernel $4\pi/q$ ($q\neq0$) and the disorder potential an Ewald sum~\cite{SM}.
At the minimum, the chemical potential is the Lagrange multiplier of the particle-number constraint, $\delta E/\delta n_{\rm ex}(\bm r) = \mu$. Scanning $N$ we obtain the curves $\mu(n_{\rm ex})$ at fixed impurity density $n_{\rm imp}$.
To compare with the measured data $\mu(n)$, where $n$ is the total density, we use that charge neutrality with the gate implies $|n| = N/(La_{\rm B}^*)^2 + qZ n_{\rm imp}$.
Since the model does not predict the absolute band edge, each calculated curve is shifted by a rigid energy offset. Apart from $n_{\rm imp}$ and $\bar\epsilon$, no other parameter is adjusted.

\begin{figure}
\includegraphics[width=0.4825\textwidth]{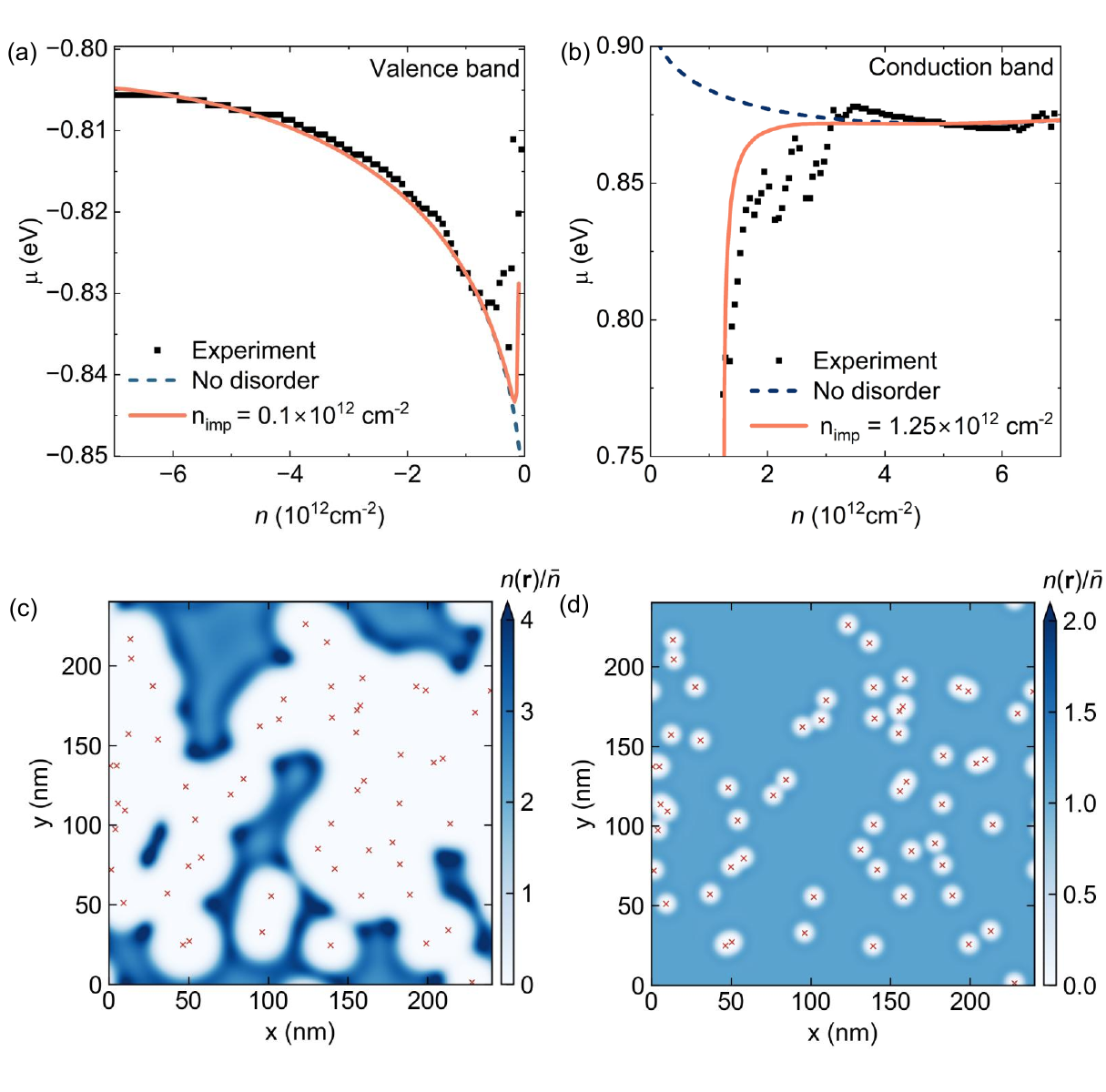}
\caption{\label{fig:fig4} Comparison between measured and calculated chemical potential (a) $\mu$ vs $n$ in the valence band of device 1 at $T=1.5$ K. Symbols show the experimental data. The dashed line shows the density-functional calculation without disorder, and the solid line shows the calculation with $n_\mathrm{imp}=0.1\times10^{12}$~cm$^{-2}$. (b) $\mu$ vs $n$ in the conduction band of device~$\#$1 at $T=1.5$ K, compared with the calculation without disorder and with $n_\mathrm{imp}=1.25\times10^{12}$~cm$^{-2}$. (c) Calculated hole density $n(\bm{r})$ in the WSe$_2$ layer, normalized to its mean $\bar{n}$, at $\bar{n}=0.054\times10^{12}$~cm$^{-2}$. The calculation uses single realization of positively charged impurities with  $n_\mathrm{imp}=0.1\times10^{12}$~cm$^{-2}$, and red symbols mark the impurity positions. At low density, holes are expelled from impurities and form isolated droplets. (d) Calculated hole density for the same impurity positions at $\bar{n}=1.0\times10^{12}$~cm$^{-2}$. At this higher density, the holes are nearly uniform, with a small depleted region around each isolated, screened impurity.}
\end{figure}

The results of the numerical calculations are compared to the experiment in \Cref{fig:fig4}(a) and (b). At high densities the disorder is screened, and both valence and conduction band data follow the LDA result without disorder (dashed line). In this regime the negative compressibility comes from the exchange-correlation contribution, and from its size we deduce the dielectric constant.
In the valence band, we find that the measured rise of $\mu$ between $|n|=1$ and $7\times10^{12}$~cm$^{-2}$ ($\approx 22$~meV) is reproduced for $\bar{\epsilon} \approx 8$, while the hBN value $\bar{\epsilon}_{\rm hBN} \approx 4.5$ of the encapsulating layers gives a rise of $\approx 65$~meV.
In this regime, $\mu$ is weakly depending on the (screened) disorder, so this value does not depend on the impurity model.
Among the possible causes of the enhancement, there is the screening of the interaction by the WSe$_2$ layer itself. The dielectric constants for bulk WSe$_2$ are 7.2~\cite{Kim2015} and 14~\cite{Beal1976} for electric fields parallel and perpendicular to the $c-$axis, respectively. The monolayer is polarizable, and the Coulomb interaction takes the Rytova-Keldysh~\cite{rytova1967,keldysh1979} form $V_{\rm K}(q)=2\pi e^2/[q(\bar\epsilon_{\rm hBN}+r_0q)]$, with $r_0\approx4.5$~nm for WSe$_2$~\cite{Berkelbach2013}. At the momenta probed by exchange, $q\sim k_{\rm F}, 2k_{\rm F}$ with $k_{\rm F}=\sqrt{2\pi n}=0.25$-$0.66$~nm$^{-1}$ for $n=1$-$7\times10^{12}$~cm$^{-2}$, the effective constant $\epsilon_{\rm eff}=\bar\epsilon_{\rm hBN}+r_0q\approx 5.6$-$10$ is compatible with the fitted value.
Finite-thickness effects, screening by the metallic gates and the limitations of the local approximation can also contribute to the value of $\bar{\epsilon}$.

At low densities, the $\mu(n)$ vs $n$ dependence is largely determined by disorder. Both bands are best described by repulsive centers,~i.e. $qZ = +1$, namely positive for holes and negative for electrons.
\Cref{fig:fig4}(a) and (b) also shows the qualitative difference between the valence and conduction band data. In the valence band, the chemical potential has a minimum at low density, while in the conduction band it rises almost monotonically.
Within our theory, this difference is captured by the impurity densities. We obtain good agreement for $n_{\rm imp} = 0.1\times10^{12}$~cm$^{-2}$ in the valence band and $n_{\rm imp} = 1.25\times10^{12}$~cm$^{-2}$ in the conduction band. 
The large difference between the two impurity densities follows from the filling sequence of \Cref{fig:fig3}(c).
The repulsive centers seen by each band carry the charge of its own carriers, and the localized states provide such charges only for electrons. When the conduction band is populated, the chemical potential lies above the in-gap states, which are filled and therefore negatively charged. When the valence band is populated, the same states lie above the chemical potential. They are empty and neutral, and the holes do not see them.
The strong disorder in the conduction band is thus a consequence of populating the in-gap states, and it explains both the monotonic rise of $\mu$ and the trapping of electrons that causes the hysteresis of \Cref{fig:fig3}. The weak disorder in the valence band, instead, produces the low-density minimum which signals a change of sign of the compressibility. This behavior can be further investigated starting from the full energy functional in Eq.~\eqref{eqn:energy_functional}. For a gas with dilute, independently screened impurities, the energy per carrier is approximately
\begin{equation}
\frac{E}{N}\simeq {\rm Ry}^*\left[\frac{1}{r_s^2}-\frac{a(r_s)}{r_s}\right]
+\frac{r_s^2}{r_{\rm imp}^2}\,\varepsilon_{\rm imp}(r_s)~.
\label{eq:EN}
\end{equation}
The first and second term are the kinetic and exchange-correlation contributions, respectively~\cite{GiulianiVignale}. The term $a(r_s)$ is constant $a = 8\sqrt{2}/(3\pi)$ for exchange alone, the correlation part comes from the parameterization of Ref.~\cite{attaccalite2002}. The last term is the impurity energy with $r_{\rm imp}\equiv 1/(a_{\rm B}^*\sqrt{\pi n_{\rm imp}})$.
We write the energy per impurity as $\varepsilon_{\rm imp}\simeq\varepsilon_0-2b/r_s$, where the constant $\varepsilon_0$ does not enter the chemical potential and the second term parameterizes the electrostatic energy of the impurity with its screening (depletion) region, whose size scales with the carrier spacing $r_s$. The parameter $b$ has the dimension of an energy, and we estimate numerically $b\approx 1.4~{\rm Ry}^*$ for valence and $b\approx 1.45~{\rm Ry}^*$ for conduction band.
Using $\mu = \partial (n_{\rm ex} E/N)/\partial n_{\rm ex}$, Eq.~\eqref{eq:EN} gives the inverse compressibility
\begin{equation}
\partial_n\mu\simeq a_{\rm B}^{*2}\left[\mathrm{Ry}^*\Big(2\pi-\frac34a_{\rm eff}(r_s)\,\pi r_s\Big)
+\frac{\pi b}{2}\frac{r_s^3}{r_{\rm imp}^2}\right],
\label{eq:dmu}
\end{equation}
where $a_{\rm eff}(r_s)$ is defined by writing the exchange-correlation contribution in the same form as the exchange-only term, so that $a_{\rm eff}=a$ for exchange alone~\cite{footnote_a_eff}.
Depending on which term dominates in Eq.~\eqref{eq:dmu}, we identify three regimes, determined by the value of the extended state density.
%$r_s<r_\kappa\equiv 8/(3a_{\rm eff})$
At high densities, $n_{\rm ex} > n_\kappa \equiv 9\pi a_{\rm eff}^2/64$, the kinetic term dominates and the compressibility is positive. For valence band we find~\cite{footnote_n_kappa} $n_\kappa\approx8.7\times 10^{12}~{\rm cm}^{-2}$, while for conduction band $n_\kappa\approx5.1\times 10^{12}~{\rm cm}^{-2}$.
%$r_\kappa<r_s<r_s^*$
For $n^* < n_{\rm ex}<n_\kappa$, exchange and correlation dominate over both the kinetic term and the disorder, and the compressibility is negative. 
%$r_s>r_s^*$
At low densities, $n < n^*$, the disorder term dominates and the compressibility becomes positive again. Here
\begin{equation}
n^* = \left(\frac{2}{3a_{\rm eff}}\frac{b}{{\rm Ry}^*}\right)n_{\rm imp}~,
%r_s^* = r_{\rm imp}\sqrt{\frac{3a_{\rm eff}}{2b}}
\end{equation}
is the point where $\partial_n\mu=0$, which is the position of the extremum of $\mu$. This extremum exists only if $n^*<n_\kappa$,~i.e. for $n_{\rm imp}<27~{\rm Ry}^* a_{\rm eff}^3/(128\pi b)$. At larger impurity densities the disorder takes over before exchange and correlation can make the compressibility negative, and $\mu$ rises monotonically, as observed in the conduction band data of \Cref{fig:fig4}(b). In that case we find that $n^*$ exists for $n_{\rm imp} \lessapprox 1.15 \times 10^{12}~{\rm cm}^{-2}$, below the value of $n_{\rm imp} = 1.25 \times 10^{12}~{\rm cm}^{-2}$ used in \Cref{fig:fig4}(b).
On the other hand, for valence band we find that a change in sign of the compressibility exists at a density $n^* \approx 0.06 \times 10^{12}~{\rm cm}^{-2}$ for $n_{\rm imp} = 0.1\times 10^{12}~{\rm cm}^{-2}$, cfr. \Cref{fig:fig4}(a).
%for $n_{\rm imp} \lessapprox 2.1 \times 10^{12}~{\rm cm}^{-2}$, well above the best-fitting value shown in \Cref{fig:fig4}(a).
We interpret the behavior at $n^*$ as a crossover between two regimes. At low densities ($n<n^*$) the carriers form isolated puddles between the impurities, the ``droplet state''~\cite{shi_2002}, as shown in \Cref{fig:fig4}(c). At higher densities they form a nearly uniform gas in which each impurity is screened by a small depletion region, as shown in \Cref{fig:fig4}(d). 

Our study provides a full mapping of chemical potential vs density for a gapped semiconductor. The experimental observations and theoretical analysis highlight the interesting competition between disorder and interactions that is always present in low-carrier-density electron gases. We also demonstrate a new phenomena that must also be universal, namely that impurity-states occupations depend hysteretically on 
gate voltage over localized-state intervals.

\textit{Acknowledgments --} The work at The University of Texas at Austin was supported by the National Science Foundation (NSF) Grant MRSEC DMR-2308817, Lyda Hill Philanthropies, the Army Research Office under Grant W911NF-22-1-0160, and Samsung Electronics Co., Ltd. (Project No. IO240304-09146-01).
K.W. and T.T. acknowledge support from the JSPS KAKENHI (Grants 21H05233 and 23H02052), the CREST (JPMJCR24A5), and JST and World Premier International Research Center Initiative (WPI), MEXT, Japan. K.U. acknowledges support from the JSPS KAKENHI (Grant 24K08195), MEXT, Japan. M.P. was supported by the European Union under grant agreement No. 101131579 - Exqiral. Views and opinions expressed are those of the author(s) only and do not necessarily reflect those of the European Union or the European Commission. Neither the European Union nor the granting authority can be held responsible for them.

\textit{Data Availability --}  All relevant data are available from the corresponding authors upon request. Source data are provided with this paper.

\clearpage
\newcommand{\smpage}[1]{%
  

\section*{Supplementary material}

# Supplemental Material for Interplay of Interactions and Disorder in the Chemical Potential of Monolayer $WSe_2$


Taeran Lee, Lorenzo Cavicchi, Yimeng Wang, Kristopher Hatch, Keiji Ueno, Kenji Watanabe, Takashi Taniguchi, Allan H. MacDonald, Marco Polini, and Emanuel Tutuc


## Contents



## I. Sample Fabrication

We describe the fabrication process of the devices studied in the main text. Figure S1 shows optical micrographs of the device following each fabrication step.

1. **Bottom gate stack**

   The hexagonal boron nitride (hBN) and graphite flakes are mechanically exfoliated onto 285 nm-thick $SiO_2$/Si substrates. The flakes are annealed in ultra-high vacuum (UHV) at 390 °C for nine hours to remove tape residues. The hBN thickness is confirmed by atomic force microscopy (AFM). We use a hemispherical polydimethylsiloxane (PDMS) stamp spin-coated with a polypropylene carbonate (PPC) adhesive film, to pick up the hBN flake and release it on the graphite flake, forming the bottom gate stack [1]. Figure S1(a) shows optical micrograph of the bottom gate, the hBN and graphite flakes are marked.

2. **Bottom graphene layer**

   Next, we prepare the bottom layer, which consists of a monolayer graphene and four graphite contacts. Following exfoliation, the graphene flake is identified optically, and its thickness is confirmed by Raman spectroscopy [2]. We use electron-beam lithography followed by $O_2$ plasma etching to pattern the graphene flake into an H-shaped structure with four terminals. A separate 6–8 nm thick graphite flake is patterned into four contacts using the same process. The patterned graphene and graphite flakes are rinsed in acetone and annealed in UHV at 410 °C for nine hours. An hBN flake is then transferred onto the graphite contacts. Following acetone cleaning and UHV anneal, the hBN/graphite stack is picked up and released on the patterned graphene, with each graphite contact aligned to one of the four graphene terminals. The resulting hBN/graphite/graphene stack is transferred onto the bottom gate, followed by acetone cleaning and UHV anneal. Figure S1(b) shows the bottom layer on the bottom gate, with the hBN flakes, graphite contacts, and patterned graphene marked.

3. **Platinum electrodes**

   The Pt electrodes are then defined by electron-beam lithography, followed by electron-beam evaporation of 2 nm Cr and 18 nm of Pt and lift-off, to provide contacts to the $WSe_2$ [3]. The contacts are annealed at 410 °C to remove resist residues [Fig. S1(c)].

4. **Top $WSe_2$ layer**

   For the top layer, we exfoliate monolayer $WSe_2$ onto a $SiO_2$/Si substrate using Ultra-tape and Gel-Pak. The monolayer is identified using a combination of optical contrast and photoluminescence [9, 10]. Following UHV anneal at 320 °C for six hours, the $WSe_2$ flake is encapsulated with hBN to minimize oxidation. The hBN/$WSe_2$ stack is picked up using PDMS/PPC stamp and released on the Pt contacts, followed by acetone cleaning and annealing at 320 °C [Fig. S1(d)]. An hBN/graphite top gate stack is subsequently transferred onto the heterostructure [Fig. S1(e)].

5. **Metallization**

   Once the heterostructure stacking is complete, we use electron-beam lithography to define etch windows above the graphite contacts [Fig. S1(f)], and remove the hBN with

$CHF_3$ plasma etching to expose the graphite contacts [Fig. S1(g)]. The electrodes and their extensions to the wire-bonding pads are then defined by electron-beam lithography [Figure S1(h)]. We finalize the sample with electron-beam evaporation of 5 nm Cr/60 nm Pd/25 nm Au followed by lift-off. Figure S1(i) shows the completed device.

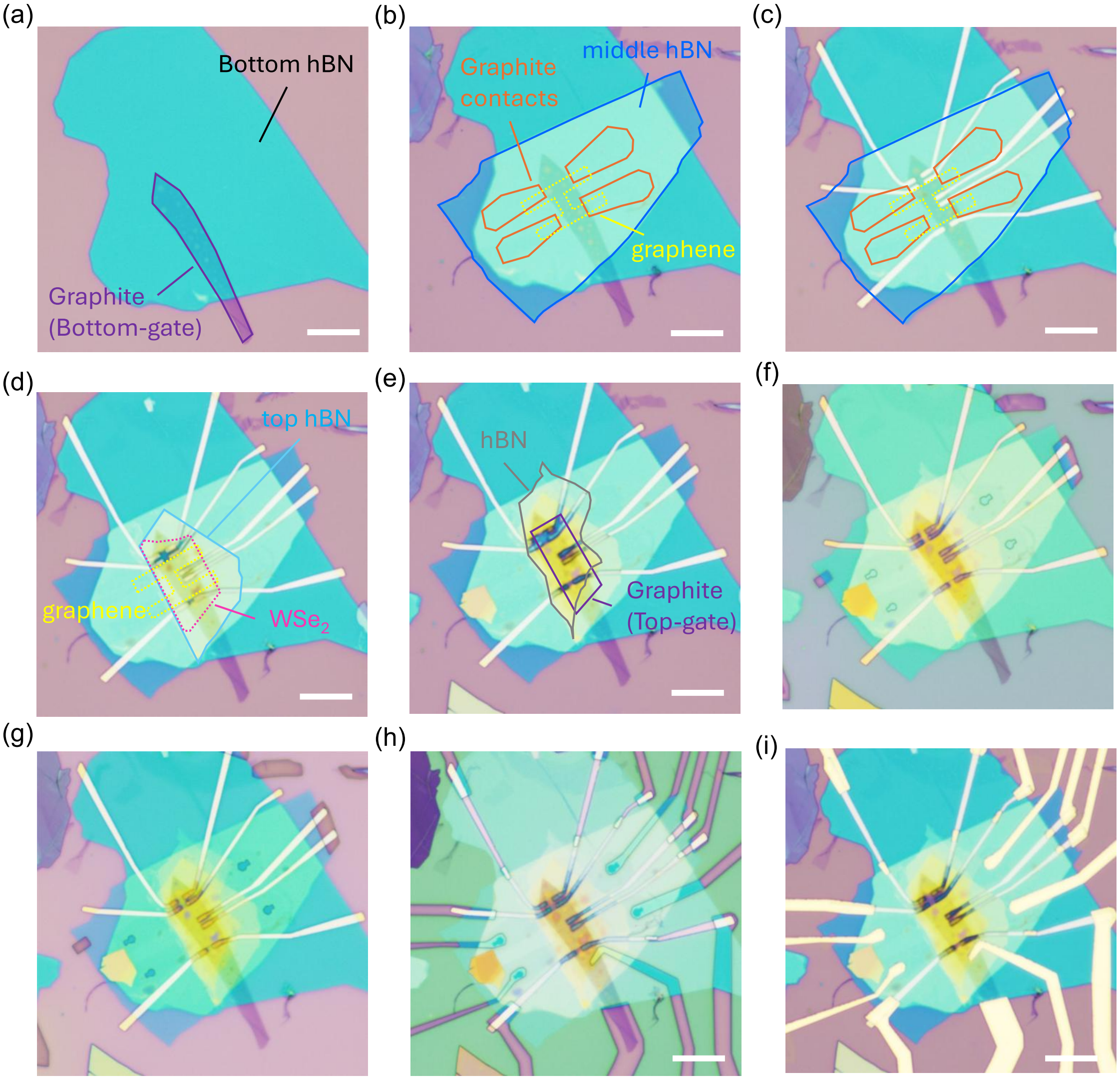


FIG. S1. Optical micrographs of the device following each fabrication step. The scale bars are 10 $\mu$m. (a) The hBN/graphite bottom gate stack. (b) The hBN/graphite/graphene bottom layer transferred onto the bottom gate; the hBN flakes, graphite contacts, and patterned graphene are marked. (c) The device with Pt contacts. (d) The hBN/$WSe_2$ stack transferred onto the Pt electrodes; the hBN and $WSe_2$ flakes are marked. (e) The hBN/graphite top gate stack transferred onto the heterostructure, (f) Etch windows above the graphite contacts defined by electron-beam lithography (g) The device following $CHF_3$ plasma etching and acetone cleaning, with the graphite contacts exposed.(h) Electrodes and their extensions to the wire-bonding pads defined by electron-beam lithography. (i) The completed device following Cr/Pd/Au evaporation and lift-off.

## II. Monolayer $WSe_2$ Transfer Characteristics

Figure S2 shows the transfer characteristics of the monolayer $WSe_2$ channel in the Device #1 of the main text, measured at $T = 1.5$ K. A bias $V_{\mathrm{D}} = 50$ mV is applied to one Pt contact (drain), while a second Pt contact (source) is grounded, with the remaining Pt contacts left floating. The drain current $I_{\mathrm{D}}$ between the two contacts is measured as a function of $V_{\mathrm{TG}}$.

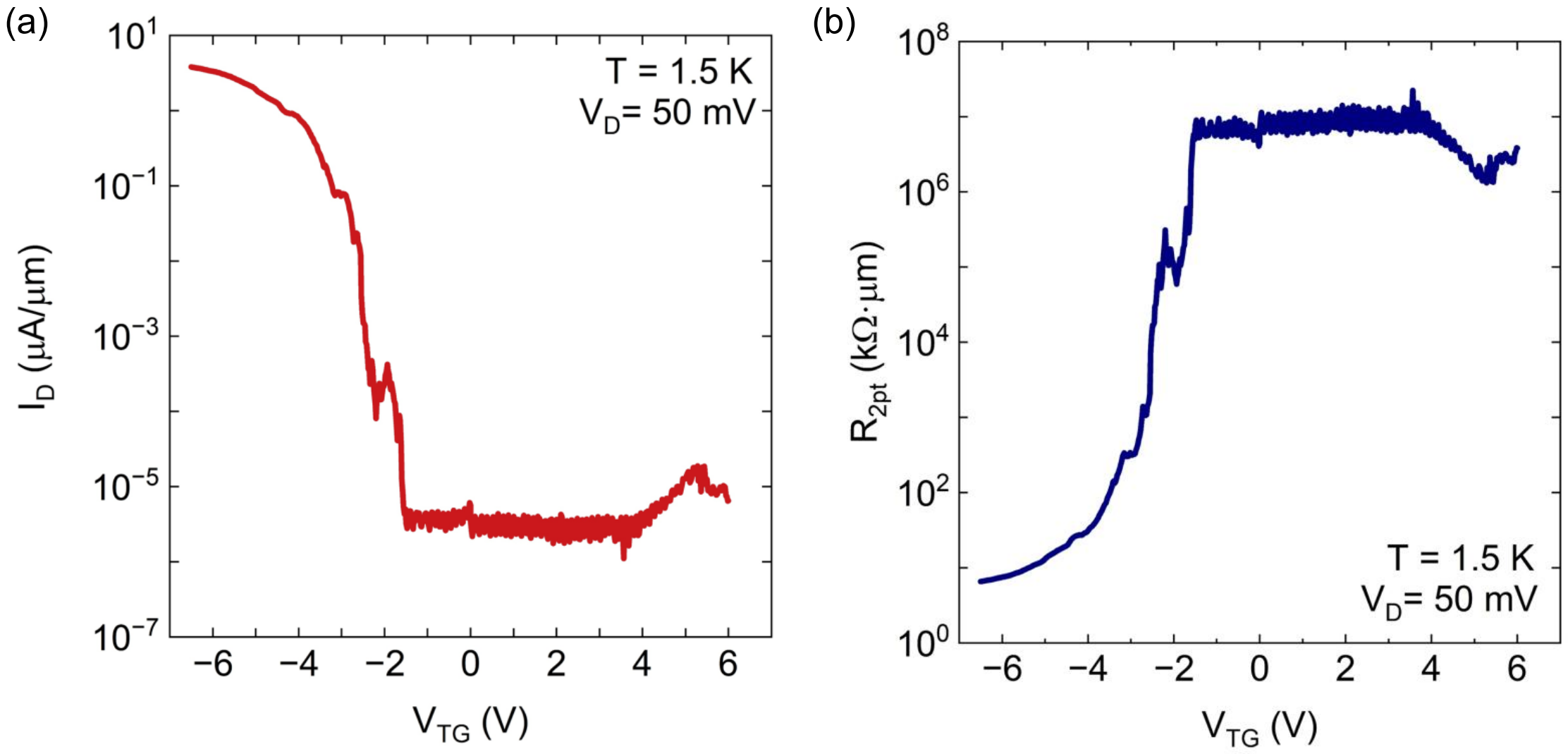


FIG. S2. (a) $\mathrm{I_D}$ vs $\mathrm{V_{TG}}$ of the $WSe_2$ channel measured at $\mathrm{V_D} = 50$ mV at $T = 1.5$ K, with a channel length $L = 10.5$ $\mu$m. While the $I_{\mathrm{D}}$ values are larger when the channel is populated with holes ($V_{\mathrm{TG}} < 0$V), the conduction band can also be populated at positive $V_{\mathrm{TG}}$ values despite the reduced $I_{\mathrm{D}}$ values. (b) $\mathrm{R_{2pt}}$ vs $\mathrm{V_{TG}}$ extracted from panel (a) data.

## III. Electrostatic Analysis

We follow the electrostatic analysis of Refs. [4–6] to derive the expressions for $\mu$ and $n$ (Eqs. 1 and 2) in the main text. In the energy band diagram shown in Figure S3, we denote $V_{\mathrm{T}}$, $V_{\mathrm{M}}$, and $V_{\mathrm{B}}$ the electrostatic potential drops across the top gate, interlayer, and bottom gate dielectrics, with capacitances per unit area $C_{\mathrm{TG}}$, $C_{\mathrm{IL}}$, and $C_{\mathrm{BG}}$, respectively. $V_{\mathrm{TG}}$, $V_{\mathrm{gr}}$, and $V_{\mathrm{BG}}$ are the voltage applied to the top gate, graphene, and bottom gate, respectively, while the $WSe_2$ layer is kept at ground. An applied voltage difference ($\Delta$V) between two

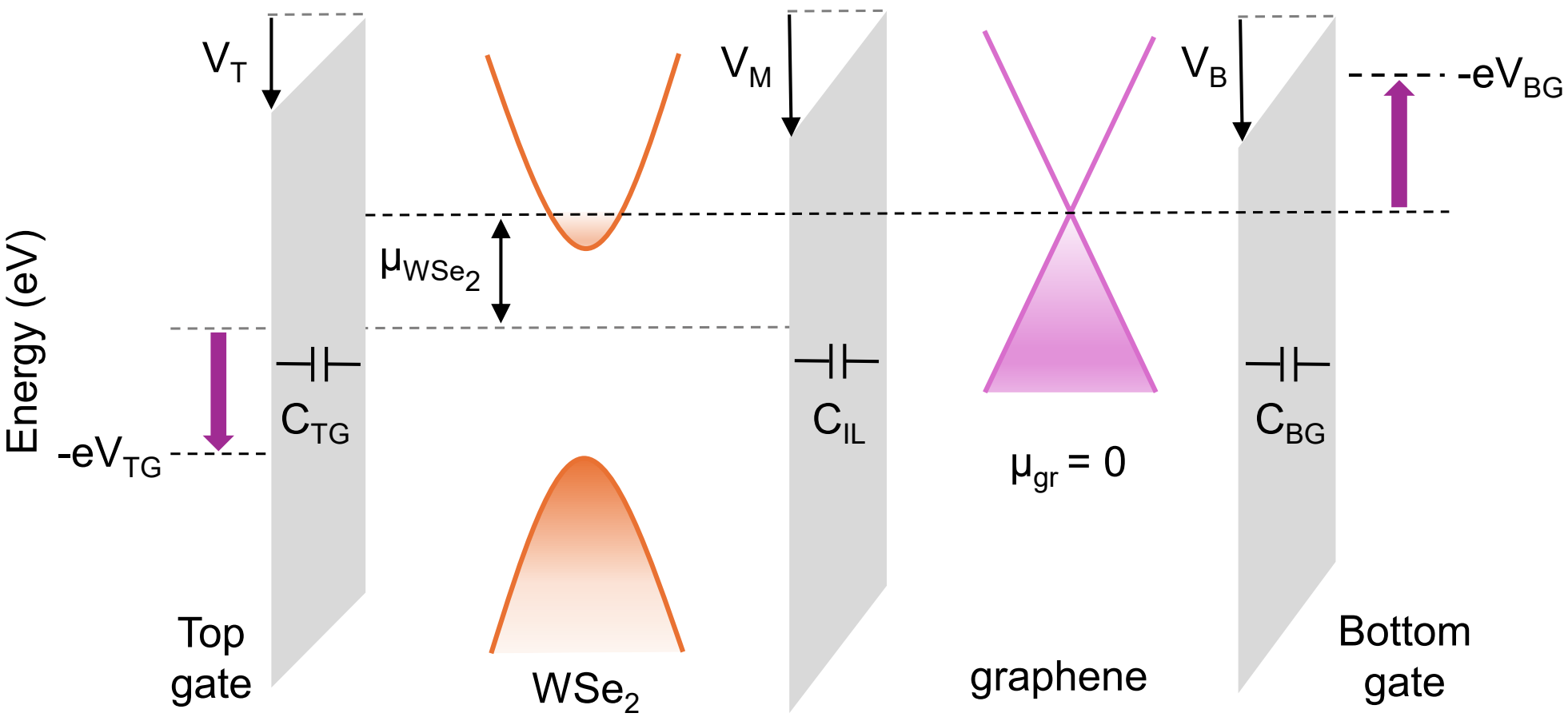


FIG. S3. Energy band diagram of the dual-gated double heterostructure with both $WSe_2$ and graphene layers grounded, and the graphene layer at charge neutrality.

electrodes separated by a dielectric can be related to the voltage-induced electrode chemical potential difference ($\Delta\mu$) and the potential drop across the dielectric ($\phi_{\mathrm{D}}$) as following: $\Delta \mathrm{V} = \phi_{\mathrm{D}} - \Delta\mu/e$; $e$ is the elementary charge. The relation between applied voltages, the potential drops and chemical potential of $WSe_2$ ($\mu$) and graphene ($\mu_{\mathrm{gr}}$) are:

$$eV_{\mathrm{TG}} = eV_{\mathrm{T}} + \mu, \tag{1}$$

$$-eV_{\mathrm{gr}} = eV_{\mathrm{M}} - (\mu - \mu_{\mathrm{gr}}), \tag{2}$$

$$e(V_{\mathrm{gr}} - V_{\mathrm{BG}}) = eV_{\mathrm{B}} - \mu_{\mathrm{gr}}. \tag{3}$$

Applying Gauss's law across the dielectrics yields

$$C_{\mathrm{TG}}V_{\mathrm{T}} = e\,(n + n_{\mathrm{gr}} + n_{\mathrm{B}})\,, \tag{4}$$

$$C_{\mathrm{IL}}V_{\mathrm{M}} = e\,(n_{\mathrm{gr}} + n_{\mathrm{B}})\,, \tag{5}$$

$$C_{\mathrm{BG}}V_{\mathrm{B}} = en_{\mathrm{B}}, \tag{6}$$

where $n$, $n_{\mathrm{gr}}$ and $n_{\mathrm{B}}$ are the electron densities of $WSe_2$, graphene and the bottom gate, respectively. The measurements are done with the graphene layer grounded ($V_{\mathrm{gr}} = 0$ V), and applying a $V_{\mathrm{BG}}$ value to bring the graphene to charge neutrality. Setting $n_{\mathrm{gr}} = 0$ and $\mu_{\mathrm{gr}} = 0$ yields:

$$C_{\mathrm{TG}}V_{\mathrm{TG}} = en - C_{\mathrm{BG}}V_{\mathrm{BG}} + \frac{\mu}{e}\,C_{\mathrm{TG}}, \tag{7}$$

$$0 = C_{\mathrm{BG}}V_{\mathrm{BG}} + \frac{\mu}{e}\,C_{\mathrm{IL}}, \tag{8}$$

which provide the expressions for $\mu$ and $n$ used in the main text.

## IV. Capacitance Measurements

The accuracy of the chemical potential measurements is linked to the $C_{\mathrm{TG}}$, $C_{\mathrm{IL}}$, and $C_{\mathrm{BG}}$ values. We determine their numerical values as described below.

### A. Top Gate Capacitance

We determine the $C_{\mathrm{TG}}$ from shubnikov–de Haas (SdH) oscillations observed from monolayer $\mathrm{WSe_2}$. We measure the longitudinal resistance $R_{\mathrm{xx}}$ of monolayer $\mathrm{WSe_2}$ vs $B$ at $V_{\mathrm{TG}} = -7$, $-6.2$, $-6$, $-5.5$, and $-5$ V, and determine the oscillation frequency $f$ via Fourier transform analysis. The hole density at each $V_{\mathrm{TG}}$ is $p = (2e/h)f$, where $h$ is Planck's constant and the density-to-frequency ratio $2e/h$ corresponds to a twofold Landau level (LL) degeneracy [7, 8]. The zero-density point, $V_{\mathrm{TG}} = -1.4$ V, is determined from the contour plot of the graphene $R_{\mathrm{xx}}$ vs $V_{\mathrm{TG}}$ and $V_{\mathrm{BG}}$ measured from the same device. Figure S4 shows $p$ vs $V_{\mathrm{TG}}$.

We then describe the relationship between $p$ and $V_{\mathrm{TG}}$ as follows. In the measurement graphene and bottom gate are grounded ($V_{\mathrm{gr}} = V_{\mathrm{BG}} = 0$ V), and $n_{\mathrm{B}} = 0$. Then Eqs. (1)–(6) yield

$$V_{\mathrm{TG}} = \frac{en}{C_{\mathrm{TG}}} + \frac{\mu}{e}\left(1 + \frac{C_{\mathrm{IL}}}{C_{\mathrm{TG}}}\right). \tag{9}$$

At large negative $V_{\mathrm{TG}}$, where the $\mathrm{WSe_2}$ is hole doped, we can set $\mu$ to be constant. Equation (9) then reduces to a linear relation between $V_{\mathrm{TG}}$ and the hole density $p = -n$,

$$V_{\mathrm{TG}} = -\frac{e}{C_{\mathrm{TG}}}\,p + \text{const.}, \qquad \left|\frac{\Delta p}{\Delta V_{\mathrm{TG}}}\right| = \frac{C_{\mathrm{TG}}}{e}. \tag{10}$$

A linear fit with the slope of yields $|\Delta p/\Delta V_{\mathrm{TG}}| = 1.37 \times 10^{12}\ \mathrm{cm^{-2}\,V^{-1}}$, which corresponds to $C_{\mathrm{TG}} = 219\ \mathrm{nF/cm^2}$ using Eq. (10).

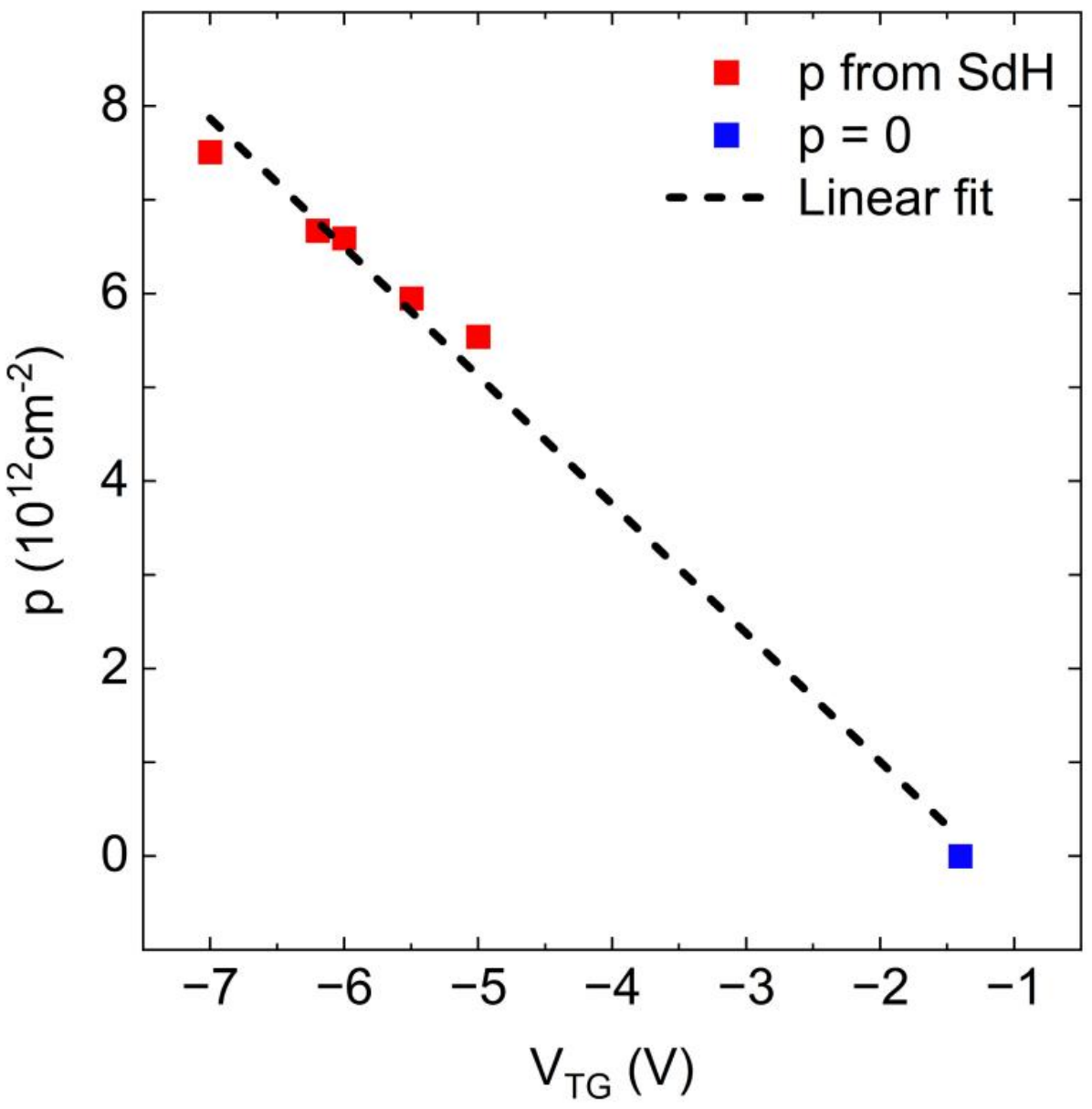


FIG. S4. Monolayer $WSe_2$ hole density ($p$) vs $V_{\mathrm{TG}}$ extracted from the sdH oscillations (red squares). The blue square marks $p = 0$ as determined from the chemical potential measurements. The dashed line shows a linear fit with a slope of $C_{\mathrm{TG}}/e$.

## B. Interlayer to Bottom Gate Capacitance Ratio

The $C_{\mathrm{IL}}/C_{\mathrm{BG}}$ ratio is determined by setting $V_{\mathrm{TG}}$ to a large negative value, and tracking the graphene CNP as a function of $V_{\mathrm{gr}}$ and $V_{\mathrm{BG}}$ (Fig. S5). Eliminating $n_{\mathrm{B}}$ from Eqs. (2), (3), (5), and (6) provides the graphene layer charge balance equation:

$$C_{\mathrm{BG}}(V_{\mathrm{BG}} - V_{\mathrm{gr}}) - C_{\mathrm{IL}}V_{\mathrm{gr}} = en_{\mathrm{gr}} - \frac{\mu}{e}C_{\mathrm{IL}} + \frac{\mu_{\mathrm{gr}}}{e}(C_{\mathrm{IL}} + C_{\mathrm{BG}}). \tag{11}$$

At graphene CNP, $n_{\mathrm{gr}} = 0$ and $\mu_{\mathrm{gr}} = 0$, Eq. (11) reduces to

$$V_{\mathrm{BG}} = \left(1 + \frac{C_{\mathrm{IL}}}{C_{\mathrm{BG}}}\right) V_{\mathrm{gr}} - \frac{\mu}{e}\frac{C_{\mathrm{IL}}}{C_{\mathrm{BG}}}. \tag{12}$$

Because $\mu$ is approximately constant at large hole densities in $\mathrm{WSe_2}$ the CNP varies linearly with the slope

$$\frac{\Delta V_{\mathrm{BG}}}{\Delta V_{\mathrm{gr}}} = 1 + \frac{C_{\mathrm{IL}}}{C_{\mathrm{BG}}}. \tag{13}$$

Figure S5 shows the contour plot of the graphene $R_{\mathrm{xx}}$ vs $V_{\mathrm{gr}}$ and $V_{\mathrm{BG}}$ measured at $V_{\mathrm{TG}} = -6.5$ V; the $R_{\mathrm{xx}}$ maxima correspond to the CNP. The CNP follows a line in the $V_{\mathrm{gr}}$–$V_{\mathrm{BG}}$ plane with slope $\Delta V_{\mathrm{BG}}/\Delta V_{\mathrm{gr}} = 2.64$, which corresponds to $C_{\mathrm{IL}}/C_{\mathrm{BG}} = 1.64$.

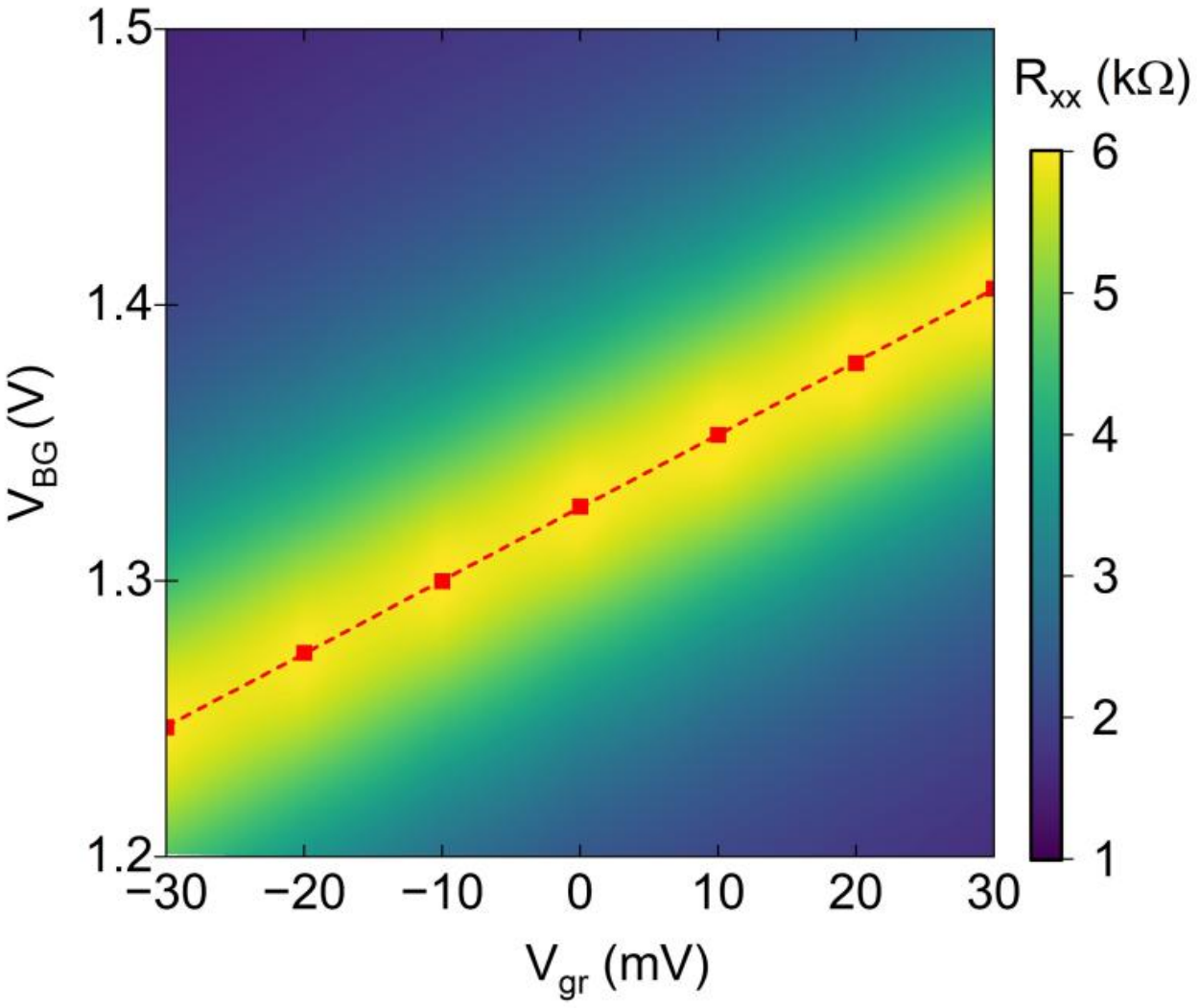


FIG. S5. Contour plot of the graphene $R_{\mathrm{xx}}$ vs $V_{\mathrm{gr}}$ and $V_{\mathrm{BG}}$. The dashed line is a linear fit to the CNP positions with slope $\Delta V_{\mathrm{BG}}/\Delta V_{\mathrm{gr}} = 2.64$, corresponding to $C_{\mathrm{IL}}/C_{\mathrm{BG}} = 1.64$.

### C. Bottom Gate Capacitance

The $C_{\mathrm{BG}}$ value is determined by probing the quantum Hall states (QHS) in the graphene layer as a function of $V_{\mathrm{BG}}$, at fixed perpendicular magnetic fields ($B$) and $V_{\mathrm{gr}} = 0$ V. Setting $V_{\mathrm{gr}} = 0$ V in Eq. (11) yields:

$$C_{\mathrm{BG}} V_{\mathrm{BG}} = e n_{\mathrm{gr}} - \frac{\mu}{e} C_{\mathrm{IL}} + \frac{\mu_{\mathrm{gr}}}{e} \left( C_{\mathrm{BG}} + C_{\mathrm{IL}} \right). \tag{14}$$

Equation (14) reduces to Eq. (8) when the graphene is charge neutral. The measurements are performed at a fixed $V_{\mathrm{TG}} = -6.5$ V, where $\mu$ is largely constant as in Sec. IV B. We probe the graphene quantum Hall states at $B = 4$ and 6 T. Figure S6(a) shows the graphene layer $R_{\mathrm{xx}}$ vs $V_{\mathrm{BG}}$ at $B = 4$ T. The $R_{\mathrm{xx}}$ minima correspond to LL filling factors $\nu = \pm 2, \pm 6, \pm 10, \ldots$, the QHS sequence of fourfold degenerate LLs of monolayer graphene. The $\nu = 0$ QHS corresponds to the CNP. The carrier density at each QHS is

$$n_{\mathrm{gr}} = \nu \, \frac{eB}{h}. \tag{15}$$

Because $\mu_{\mathrm{gr}}$ changes with $\nu$, its contribution to $V_{\mathrm{BG}}$ is included using the graphene LL energies [11]

$$E_N = \mathrm{sgn}(N) \, v_{\mathrm{F}} \sqrt{2 e \hbar B |N|}, \tag{16}$$

where $N$ is the LL index, $v_{\mathrm{F}}$ is the Fermi velocity of graphene, and $\hbar = h/2\pi$. At $\nu = \pm 2, \pm 6, \pm 10, \ldots$ the chemical potential lies between two adjacent LLs, and is defined as the midpoint of the gap,

$$\mu_\nu = \mathrm{sgn}(\nu) \, \frac{v_{\mathrm{F}} \sqrt{2 e \hbar B}}{2} \left( \sqrt{\frac{|\nu| + 2}{4}} + \sqrt{\frac{|\nu| - 2}{4}} \right), \tag{17}$$

with $\mu_\nu = 0$ at $\nu = 0$. Substituting $n_{\mathrm{gr}}$ and $\mu_{\mathrm{gr}} = \mu_\nu$ into Eq. (14) yields

$$V_{\mathrm{BG}} = \frac{e}{C_{\mathrm{BG}}} \left( \frac{eB}{h} \right) \nu + \frac{\mu_\nu}{e} \left( 1 + \frac{C_{\mathrm{IL}}}{C_{\mathrm{BG}}} \right) + S, \tag{18}$$

where $S = -\mu_{\mathrm{WSe_2}} C_{\mathrm{IL}} / (e C_{\mathrm{BG}})$ is constant, and equals $V_{\mathrm{BG}}$ at $\nu = 0$.

If we define an adjusted bottom gate voltage as

$$V'_{\mathrm{BG}} = V_{\mathrm{BG}} - \frac{\mu_\nu}{e} \left( 1 + \frac{C_{\mathrm{IL}}}{C_{\mathrm{BG}}} \right) - S, \tag{19}$$

with $C_{\mathrm{IL}} / C_{\mathrm{BG}} = 1.64$, as determined from Fig. S5, then Eq. (18) reduces to

$$V'_{\mathrm{BG}} = \frac{e}{C_{\mathrm{BG}}} \left( \frac{eB}{h} \right) \nu = \frac{e n_{\mathrm{gr}}}{C_{\mathrm{BG}}} \tag{20}$$

Figure S6(b) summarizes $en_{\mathrm{gr}}$ vs $V_{\mathrm{BG}}$ determined from QHSs at $B = 4$ T and 6 T. The data at both magnetic fields follow a single line, with linear fit slope corresponding to $C_{\mathrm{BG}} = 90$ nF/cm$^2$. Using $C_{\mathrm{IL}}/C_{\mathrm{BG}} = 1.64$, we obtain $C_{\mathrm{IL}} = 148$ nF/cm$^2$.

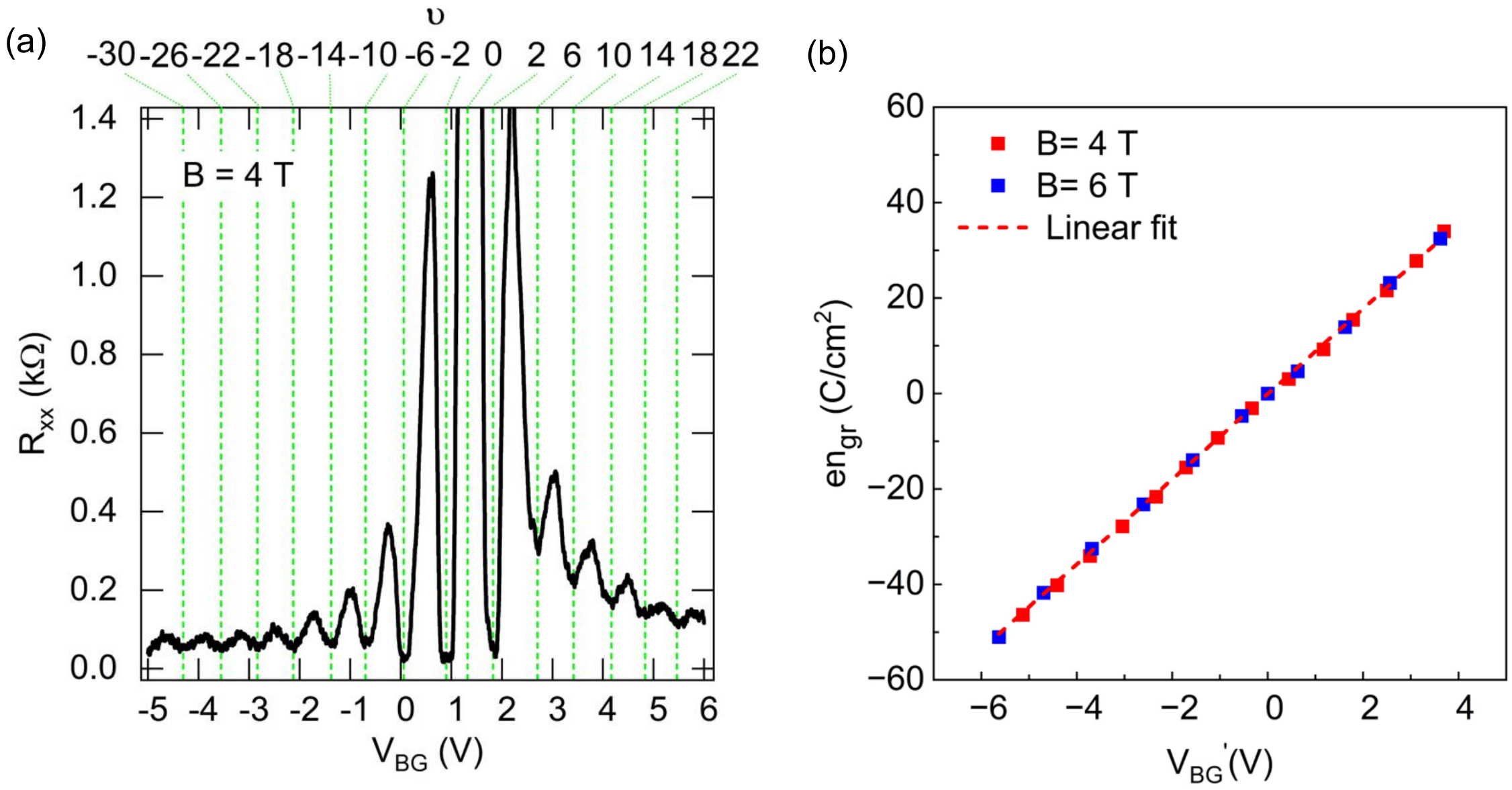


FIG. S6. (a) Graphene layer $R_{\mathrm{xx}}$ vs $V_{\mathrm{BG}}$ measured at $B = 4$ T and $V_{\mathrm{TG}} = -6.5$ V. The dashed lines mark the QHS filling factors $\nu$ (top axis). (b) Graphene charge density $en_{\mathrm{gr}}$ vs $V'_{\mathrm{BG}}$ at $B = 4$ T (red squares) and $B = 6$ T (blue squares). The dashed line is a linear fit to the data.

## V. Details on the Numerical Calculations

The ground-state carrier density $n(\boldsymbol{r})$ minimizes

$$E[n] = T[n] + E_{\mathrm{H}}[n] + E_{\mathrm{xc}}[n] + E_{\mathrm{dis}}[n], \tag{21}$$

where $T$ is the kinetic term, $E_{\mathrm{xc}}$ the local exchange-correlation term, $E_{\mathrm{H}}$ the Hartree term and $E_{\mathrm{dis}}$ the energy in the impurity potential. The density is written as $n(\boldsymbol{r}) = \chi^2(\boldsymbol{r})$, which keeps it non-negative, and $\chi(\boldsymbol{r})$ is varied at fixed carrier number $\int d^2\boldsymbol{r}\, n(\boldsymbol{r}) = N$. The chemical potential $\mu$ is the Lagrange multiplier that enforces this constraint. All quantities are physical: lengths, densities and energies carry their own units, and the effective Bohr radius $a_B^* = \bar{\epsilon}\hbar^2/(m^* e^2)$ and the effective Rydberg $\mathrm{Ry}^* = e^2/(2\bar{\epsilon}a_B^*)$ appear explicitly as conversion factors, through $e^2/\bar{\epsilon} = 2\,\mathrm{Ry}^* a_B^*$ and $\hbar^2/m^* = 2\,\mathrm{Ry}^*(a_B^*)^2$.

We simulate the 2D gas in a square cell of side $L = 256\,a_{\mathrm{B}}^*$ with periodic boundary conditions. The cell is repeated by the lattice translations $\boldsymbol{T} = L(m_1, m_2)$, with $m_i$ integers, and every field satisfies $f(\boldsymbol{r} + \boldsymbol{T}) = f(\boldsymbol{r})$. Fields are sampled on an $N_g \times N_g = 550 \times 550$ grid of points $\boldsymbol{r}_j$ with spacing $\Delta x = L/N_g \approx 0.47\,a_{\mathrm{B}}^*$. A periodic field is a Fourier series over the grid wave vectors $\boldsymbol{q} = 2\pi(m_1, m_2)/L$, with coefficients

$$\tilde{f}(\boldsymbol{q}) = \Delta x^2 \sum_j f(\boldsymbol{r}_j)\, e^{-i\boldsymbol{q}\cdot\boldsymbol{r}_j}, \qquad f(\boldsymbol{r}) = \frac{1}{L^2} \sum_{\boldsymbol{q}} \tilde{f}(\boldsymbol{q})\, e^{i\boldsymbol{q}\cdot\boldsymbol{r}}, \tag{22}$$

computed with the fast Fourier transform (FFT) [14]. The grid resolves wave vectors only up to the Nyquist value $q_N = \pi/\Delta x = \pi N_g/L = 6.75\,(a_{\mathrm{B}}^*)^{-1}$.

We now explicit the expression of the exchange and correlation functional, and how the Hartree and disorder terms of the energy functional introduced in the main text in Eq. (3) are evaluated on the grid with PBC.

### A. Exchange and Correlation Parameterization

For the sake of completeness, we provide here the detailed parameterization of the exchange-correlation functional $E_{\mathrm{xc}}[n]$, appearing in Eq. (21), as derived in Ref. [12].

Within the local density approximation (LDA), the exchange-correlation energy is taken as

$$E_{xc}[n] = \mathrm{Ry}^* \int n(\boldsymbol{r})\, \epsilon_{\mathrm{xc}}\big(r_s(\boldsymbol{r})\big)\, d^2\boldsymbol{r}, \qquad r_s(\boldsymbol{r}) = \frac{1}{a_{\mathrm{B}}^* \sqrt{\pi\, n(\boldsymbol{r})}}, \tag{23}$$

where $\epsilon_{\mathrm{xc}}(r_s) = \epsilon_{\mathrm{x}}(r_s) + \epsilon_{\mathrm{c}}(r_s)$ is the exchange-correlation energy per particle of the uniform, strictly 2D electron gas, and $r_s$ is its dimensionless Wigner-Seitz radius.

The exchange energy per particle can be computed exactly [13]

$$\epsilon_{\mathrm{x}}(r_s) = -\frac{8\sqrt{2}}{3\pi \, r_s}. \tag{24}$$

For the correlation energy per particle we use the fit of Ref. [12] which used fixed-node diffusion Monte Carlo energies with backflow correlations. For the unpolarized gas it reads

$$\epsilon_{\mathrm{c}}(r_s) = \alpha(r_s) = A + \left(B\,r_s + C\,r_s^2 + D\,r_s^3\right) \ln\!\left(1 + \frac{1}{E\,r_s + F\,r_s^{3/2} + G\,r_s^2 + H\,r_s^3}\right), \tag{25}$$

The parameters are listed in Table S1. $A$, $B$, $C$ and $D$ are in $\mathrm{Ry}^*$, while $E$, $F$, $G$ and $H$ are dimensionless.

| $A$ ($\mathrm{Ry}^*$) | $B$ ($\mathrm{Ry}^*$) | $C$ ($\mathrm{Ry}^*$) | $D$ ($\mathrm{Ry}^*$) | $E$ | $F$ | $G$ | $H$ |
|---|---|---|---|---|---|---|---|
| $-0.3850^*$ | $0.1726272^*$ | 0.1144768 | $6.72595 \times 10^{-3}$ | 1.0022 | $-0.02069$ | 0.33997 | $1.747 \times 10^{-2}$ |

TABLE S1. Parameters of Eq. (25) in effective Rydberg units for $A$, $B$, $C$, and $D$, from the unpolarized ($i = 0$) column of Table II of Ref. [12]. Values marked with $^*$ are fixed by exact conditions.

## B. Hartree Term

The Hartree contribution to the electron-electron interaction energy is

$$E_{\mathrm{H}} = \mathrm{Ry}^* a_{\mathrm{B}}^* \iint d^2\boldsymbol{r}\, d^2\boldsymbol{r}' \, \frac{\delta n_{\mathrm{ex}}(\boldsymbol{r})\, \delta n_{\mathrm{ex}}(\boldsymbol{r}')}{|\boldsymbol{r} - \boldsymbol{r}'|}, \tag{26}$$

$\delta n_{\mathrm{ex}} = n_{\mathrm{ex}} - \bar{n}_{\mathrm{ex}}$ is the density fluctuation of the extended states around its mean value. Introducing the Fourier transform

$$V_{\mathrm{H}}(\boldsymbol{r}) = \frac{1}{L^2} \sum_{\boldsymbol{q} \neq 0} \frac{4\pi}{q} \, \tilde{n}(\boldsymbol{q}) \, e^{i\boldsymbol{q}\cdot\boldsymbol{r}} \ , \tag{27}$$

the functional of Eq. (26) can be written in the simple form $E_{\mathrm{H}} = \frac{1}{2}\mathrm{Ry}^* a_{\mathrm{B}}^* \int d^2\boldsymbol{r}\, n(\boldsymbol{r}) V_{\mathrm{H}}(\boldsymbol{r})$. The $\boldsymbol{q} = 0$ term is omitted because of the positively charged background. The sum in Eq. (27) runs over the grid wave vectors only, and it is computed in Fourier space by computing one FFT of $n(\boldsymbol{r})$, a subsequent multiplication by $4\pi/q$, and one inverse FFT. Because $n(\boldsymbol{r})$ is itself smooth and continuous on the finite grid, this is the exact periodic Coulomb sum.

### C. Disorder Potential

The disorder considered in the main text is produced by a set of point charges $Ze$ standing on a plane at a distance $d$ from the 2D carrier gas plane at random positions $\boldsymbol{r}_i$, with total density $n_{\mathrm{imp}}$ such that there are $N_{\mathrm{imp}} = \mathrm{floor}[n_{\mathrm{imp}}L^2]$ charges, where the “floor” operation takes the integer part of the number. For a carrier of charge $qe$ ($q = -1$ electrons, $q = +1$ holes), the potential energy is

$$V_{\mathrm{dis}}(\boldsymbol{r}) = \mathrm{Ry}^* a_{\mathrm{B}}^* \sum_i \frac{2qZ}{\sqrt{|\boldsymbol{r} - \boldsymbol{r}_i|^2 + d^2}} \ , \tag{28}$$

where $\boldsymbol{T}$ runs over the lattice translations $L(m_1, m_2)$ and we assume zero cell average. The sum over $\boldsymbol{T}$ includes every periodic copy (image) of each impurity. The disorder enter the functional as an external potential, $E_{\mathrm{dis}} = \int d^2\boldsymbol{r}\, n(\boldsymbol{r})\, V_{\mathrm{dis}}(\boldsymbol{r})$. The Fourier transform of the disorder potential is given by

$$\tilde{V}_{\mathrm{dis}}(\boldsymbol{q}) = \mathrm{Ry}^* a_{\mathrm{B}}^* \ (qZ)\, \frac{4\pi}{|\boldsymbol{q}|}\, e^{-|\boldsymbol{q}|d}\, \tilde{\rho}_{\mathrm{imp}}(\boldsymbol{q}) \quad (\boldsymbol{q} \neq 0) \tag{29}$$

where $\rho_{\mathrm{imp}}(\boldsymbol{r}) = \sum_{i,\boldsymbol{T}} \delta(\boldsymbol{r} - \boldsymbol{r}_i - \boldsymbol{T})$ is the impurity number density.

The lattice sum over images in Eq. (28) could be in principle summed term by term, but the convergence is extremely slow. With the Ewald construction [15–17], we can split the kernel of the potential into a short-range part, which is summed in real space where it decays fast, and a smooth long-range part, which is summed in Fourier (reciprocal) space where its coefficients decay fast. With $s = \sqrt{r^2 + d^2}$ the 3D distance between a point of the gas and an impurity,

$$\frac{2}{s} = \frac{2\,\mathrm{erfc}(\alpha s)}{s} + \frac{2\,\mathrm{erf}(\alpha s)}{s}, \tag{30}$$

where $\mathrm{erf}(x) = (2/\sqrt{\pi}) \int_0^x e^{-t^2} dt$ is the error function and $\mathrm{erfc} = 1 - \mathrm{erf}$ its complement. Physically, the second term $K_{\mathrm{long}} \equiv \frac{2\,\mathrm{erf}(\alpha s)}{s}$ is the potential of the impurity charge smeared into a Gaussian of width $\sim 1/\alpha$, while the first one $K_{\mathrm{real}} \equiv \frac{2\,\mathrm{erfc}(\alpha s)}{s}$ is the difference between the point charge and that Gaussian. We notice that $K_{\mathrm{real}}$ decays as $e^{-\alpha^2 s^2}$, so only images close to $\boldsymbol{r}$ contribute. Moreover, it is finite at $\boldsymbol{r} = \boldsymbol{0}$ and equal to $K_{\mathrm{real}}(0) = 2\,\mathrm{erfc}(\alpha d)/d$. On the other hand, $K_{\mathrm{long}}$ is smooth, so its sum over all images is a rapidly converging Fourier series with coefficients $L^{-2}\hat{K}_{\mathrm{rec}}(|\boldsymbol{q}|)$. Its coefficient is the 2D transform of the full kernel, $\int d^2r\, e^{-i\boldsymbol{q}\cdot\boldsymbol{r}}\, 2/s = 4\pi e^{-|\boldsymbol{q}|d}/|\boldsymbol{q}|$, minus the transform of $K_{\mathrm{real}}$. This gives the quasi-2D Ewald kernel for charges on a 2D lattice seen from outside their plane [17, 18]:

$$\hat{K}_{\mathrm{rec}}(|\boldsymbol{q}|) = \frac{2\pi}{|\boldsymbol{q}|}\Big[e^{-|\boldsymbol{q}|d}\,\mathrm{erfc}\Big(\frac{|\boldsymbol{q}|}{2\alpha} - \alpha d\Big) + e^{|\boldsymbol{q}|d}\,\mathrm{erfc}\Big(\frac{|\boldsymbol{q}|}{2\alpha} + \alpha d\Big)\Big]. \tag{31}$$

It decays as $e^{-|\boldsymbol{q}|^2/4\alpha^2}$, and for $\alpha \to \infty$ (all of the kernel in Fourier space) it tends to $4\pi e^{-|\boldsymbol{q}|d}/|\boldsymbol{q}|$.

The impurities are assigned to the grid with cloud-in-cell weights [19]. Each charge is split among the four corners of the grid cell that contains it, with bilinear weights $(1-f_x)(1-f_y)$, $f_x(1-f_y)$, $(1-f_x)f_y$, $f_x f_y$, where $(f_x, f_y) \in [0,1)^2$ is its fractional position in the cell. This conserves both the charge and the centre of charge (dipole moment) of each impurity on any grid, which allows grid-convergence at fixed disorder.

The resulting grid density $\rho_{\mathrm{imp}}(\boldsymbol{r}_j)$ is convolved with both kernels in one Fourier-space step [20],

$$V_{\mathrm{dis}}(\boldsymbol{r}_j) = \mathrm{Ry}^* a_{\mathrm{B}}^* \, (qZ)\, \mathcal{F}^{-1}\Big\{\tilde{\rho}_{\mathrm{imp}}(\boldsymbol{q})\big[\tilde{K}_{\mathrm{real}}(\boldsymbol{q}) + \hat{K}_{\mathrm{rec}}(|\boldsymbol{q}|)\big]\Big\}, \tag{32}$$

where $\mathcal{F}^{-1}$ is the inverse FFT. Here $\tilde{K}_{\mathrm{real}}(\boldsymbol{q}) = \Delta x^2 \sum_j K_{\mathrm{real}}(\boldsymbol{r}_j) e^{-i\boldsymbol{q}\cdot\boldsymbol{r}_j}$ is the discrete Fourier transform of $K_{\mathrm{real}}$ computed at the minimum-image displacements, i.e. each grid displacement is replaced by its shortest periodic copy, $\boldsymbol{r}_j \in [-L/2, L/2)$. We also set $\hat{K}_{\mathrm{rec}}(q = 0) = 0$. The combined kernel depends only on $(N_g, L, d, \alpha)$, so it is built once and stored, with allows each evaluation to costs only one forward and one inverse FFT. For the numerical results presented in the main text and in the next Sections of this Supplemental Material, we set $\alpha = 8/L$.

## D. Calculation of the Chemical Potential

Each band is treated as a single parabolic band of carriers with mass $m^* = 0.46\,m_e$ (valence band, holes) or $m^* = 0.35\,m_e$ (conduction band, electrons) and degeneracy $g = 2$, in a medium of dielectric constant $\bar{\epsilon}$. This sets the effective Bohr radius $a_{\mathrm{B}}^* = \bar{\epsilon}\hbar^2/(m^*e^2)$ and the effective Rydberg $\mathrm{Ry}^* = e^2/(2\bar{\epsilon}a_{\mathrm{B}}^*)$. At $\bar{\epsilon} = 8$, $a_{\mathrm{B}}^* = 0.939$ nm and $\mathrm{Ry}^* = 95.7$ meV in the valence band, and $a_{\mathrm{B}}^* = 1.234$ nm and $\mathrm{Ry}^* = 72.8$ meV in the conduction band. A disorder realization is produced once, with a recorded random seed, and kept fixed while the carrier number $N$ in the cell (of side $L = 256\ a_{\mathrm{B}}^*$) is varied. For each $N$, the energy functional $E[n]$ is minimized directly [21, 22], independently for each $N$ and starting from a uniform density. The density is written as $n = \chi^2$, which keeps it non-negative and turns the von Weizsäcker term into a quadratic form in $\chi$, and $\int \chi^2\,d^2r = N$ is imposed exactly. The minimization is done with a gradient-based optimizer, here the limited-memory BFGS (L-BFGS) method [23–25]. In particular, we implemented a projected form where the gradient $\delta E/\delta\chi$ is projected onto the constraint surface, and after each step $\chi$ is rescaled back onto it, i.e. a retraction onto the sphere $\int \chi^2 = N$ [26]. At the minimum, $\delta E/\delta\chi = 2\mu\chi$, where the Lagrange multiplier $\mu$ is the chemical potential. The latter is obtained as

$$\mu = \frac{\int \chi\,(\delta E/\delta\chi)\,d^2r}{2\int \chi^2\,d^2r}. \tag{33}$$

Convergence is measured by how well this stationarity condition is satisfied. Writing $g = \delta E/\delta\chi$ and $g_\perp = g - 2\mu\chi$, the part of the gradient not parallel to $\chi$ which vanishes at a true constrained minimum, we use the relative residual

$$r_\chi = \frac{\|g_\perp\|}{2|\mu|\,\|\chi\|}, \quad \text{with} \quad \|f\| = \left(\frac{1}{L^2}\int f^2\,d^2r\right)^{1/2}, \tag{34}$$

i.e. the root-mean-square residual divided by the root-mean-square size of the term $2\mu\chi$ it is compared with. A minimization is accepted as converged when $r_\chi$ is smaller than a tolerance $\eta = 10^{-6}$. The result is a curve $\mu(N)$, in units of $\mathrm{Ry}^*$, for that realization of the disorder.

In order to map the result of this procedure to the measured chemical potential, we implemented three more steps. (i) We convert to the physical carrier density $n_{\mathrm{ex}} = N/(La_{\mathrm{B}}^*)^2$ and $\mu$ to eV via multiplication by $\mathrm{Ry}^*$. (ii) Because the impurities repel the carriers, charge neutrality with the gate gives the gate-induced density $|n_{\mathrm{gate}}| = n_{\mathrm{ex}} + n_{\mathrm{imp}}$. Valence-band

curves are computed for holes and plotted at negative density, $n \equiv n_{\text{gate}} = -(p_{\text{ex}} + n_{\text{imp}})$, with the electron chemical potential $\mu_e = -\mu_h$. Conduction-band curves are plotted at $n \equiv n_{\text{gate}} = +(n_{\text{ex}} + n_{\text{imp}})$. (iii) The model gives $\mu$ relative to the band edge, whose absolute position is not predicted within out theoretical framework. Each curve is therefore shifted by one rigid energy offset, fitted via least squares to the measured $\mu(n_{\text{gate}})$ in the high-density window, where disorder has the least effect. The offset is fitted separately for every plotted curve, including the clean one ($n_{\text{imp}} = 0$).

## E. Dielectric Constant Dependence

The dielectric constant enters only through the effective units: at fixed physical density, $a_{\text{B}}^* \propto \bar{\epsilon}$ and $\text{Ry}^* \propto \bar{\epsilon}^{-2}$. We repeat the calculation for $\bar{\epsilon} = 4.5$ (hBN), 5, 6, 7 and 8, keeping the physical parameters fixed: $n_{\text{imp}} = 0.1 \times 10^{12}$ $\text{cm}^{-2}$ positive impurities in the valence band and $d = 0.35$ nm. In effective units, the cell ($L = 256\, a_{\text{B}}^*$, $550 \times 550$ grid) and the functional are unchanged, while the reduced impurity density $n_{\text{imp}}(a_{\text{B}}^*)^2$ grows as $\bar{\epsilon}^2$ and the reduced setback $d/a_{\text{B}}^*$ falls as $\bar{\epsilon}^{-1}$. Each $\bar{\epsilon}$ uses one realization. Curves are converted to physical units with the $a_{\text{B}}^*$ and $\text{Ry}^*$ of their own $\bar{\epsilon}$, and the rigid offset is refitted for each $\bar{\epsilon}$. The result is shown in Figure S7. We find the best agreement for $\bar{\epsilon} = 8$, the value used in the main text.

## F. Impact of the Coulomb Impurity Density on Chemical Potential

For fixed $\bar{\epsilon} = 8$ and distance of the impurities plane $d = 0.35$ nm, the calculation is repeated for a series of impurity densities. In the valence band we use positive impurities with $n_{\text{imp}} = 0.1$, 0.2, 0.3, 0.5, 1 and $2 \times 10^{12}$ $\text{cm}^{-2}$. In the conduction band we use negative impurities with $n_{\text{imp}} = 1$, 1.25, 1.5, 1.75 and $2 \times 10^{12}$ $\text{cm}^{-2}$. In the cell, $10^{12}$ $\text{cm}^{-2}$ corresponds to $n_{\text{imp}}(La_{\text{B}}^*)^2 \approx 580$ impurities in the valence band and $\approx 1000$ in the conduction band. Each curve is a single realization with its own random seed. The results are show in Figure S8.

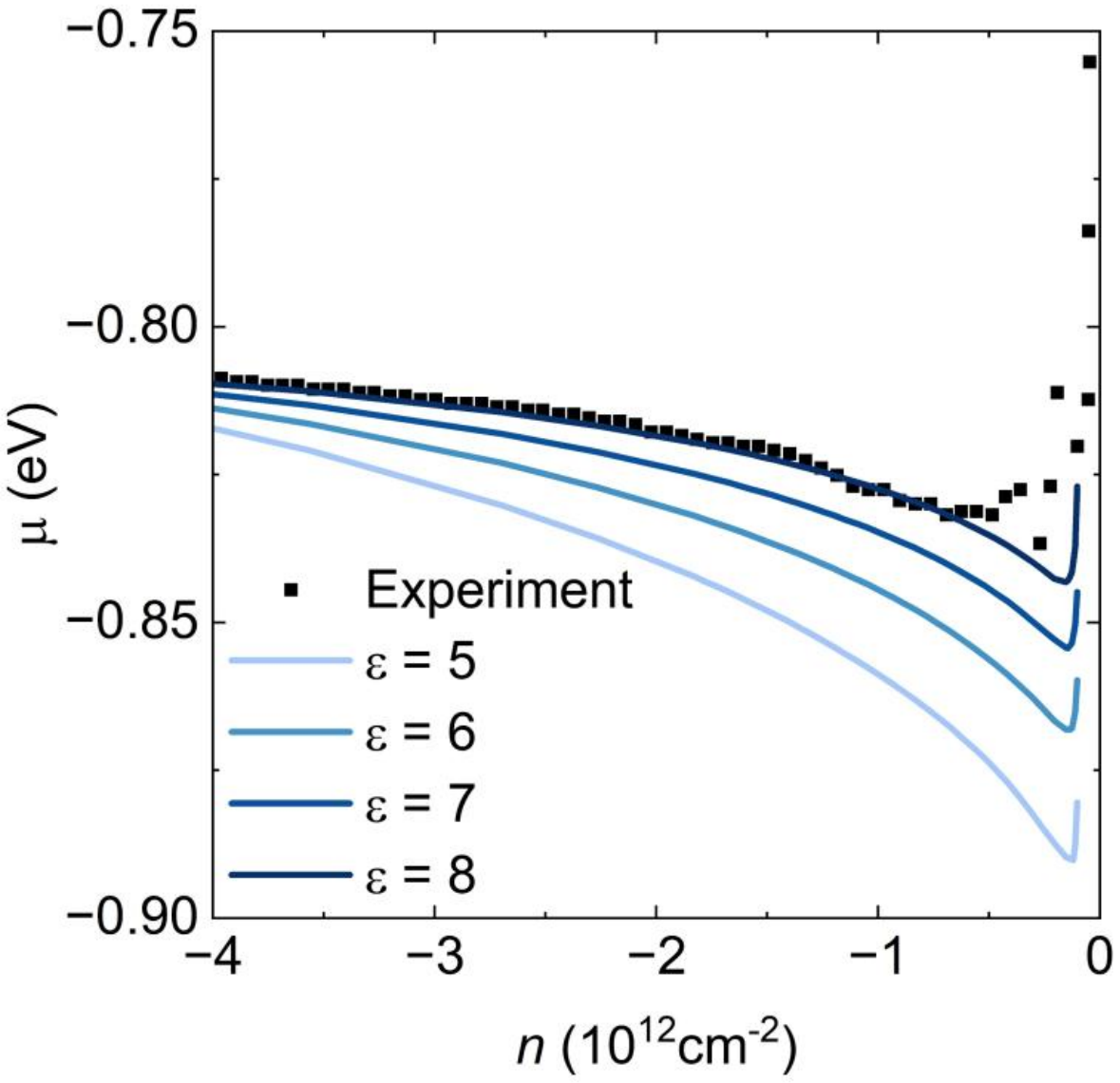


FIG. S7. Valence band's chemical potential $\mu$ as a function of total density $n$ obtained at fixed $n_{\text{imp}} = 0.1 \times 10^{12}$ cm$^{-2}$ and $d = 0.35$ nm and compared with the experimental data (black squares). Different curves refer to different values of the static dielectric constant $\bar{\epsilon}$. The best agreement is found for $\bar{\epsilon} = 8$. Each curve is shifted by a rigid energy offset fitted to the data.

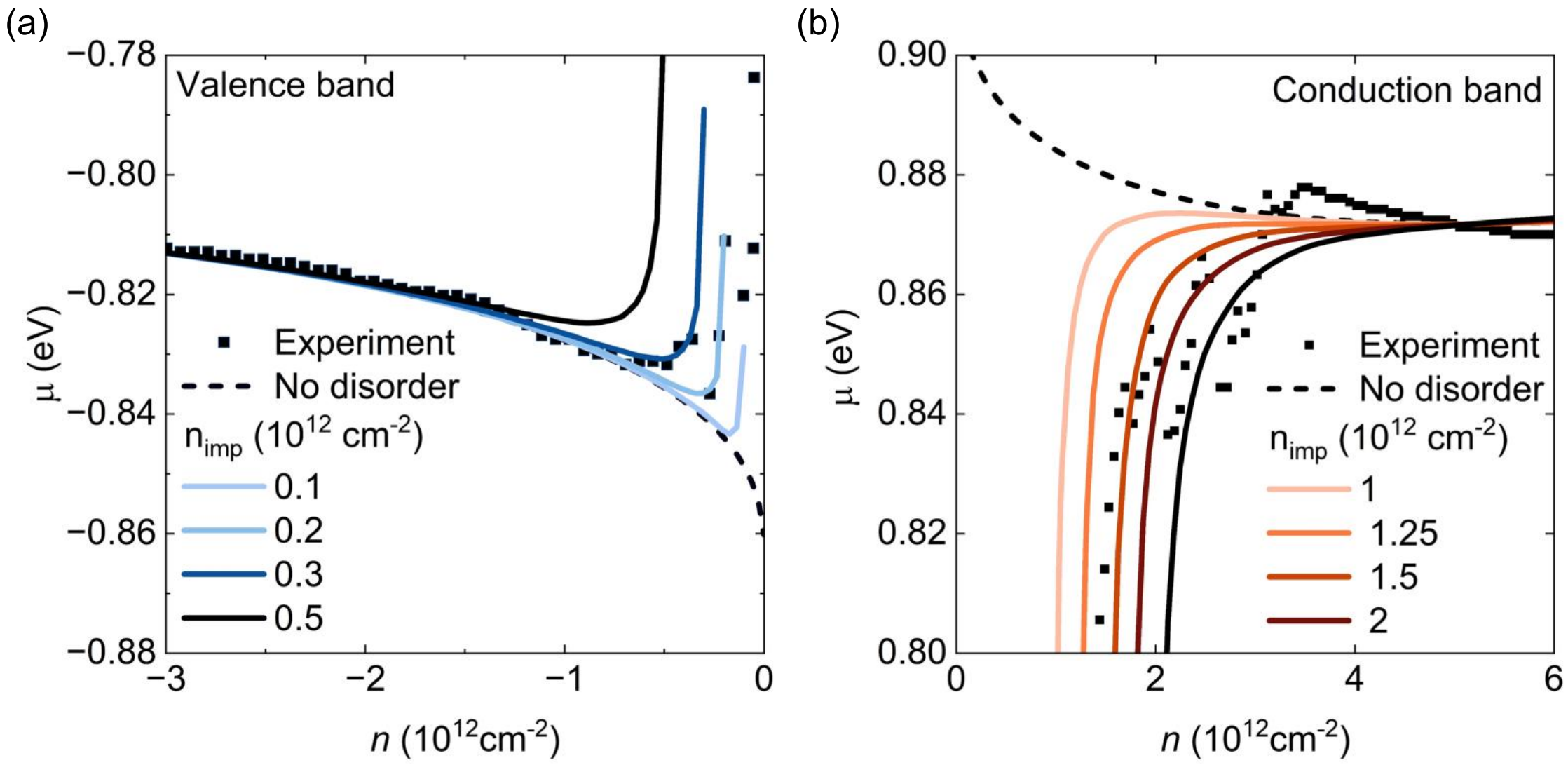


FIG. S8. Chemical potential $\mu$ as a function of the gate-induced density $n$, computed at $\bar{\epsilon} = 8$ and $d = 0.35$ nm for several impurity densities $n_{\mathrm{imp}}$ (in units of $10^{12}$ $\mathrm{cm}^{-2}$), compared with the experimental data (black squares). (a) Valence band, positive impurities; (b) conduction band, negative impurities. The measured behavior is best reproduced with $n_{\mathrm{imp}} \approx 0.1$-$0.2$ in the valence band and $n_{\mathrm{imp}} \approx 1.25$-$1.5$ in the conduction band. Each curve is shifted by a rigid energy offset fitted to the data.


  {\color{white} .}
  \newpage
}
\smpage{1}
\smpage{2}
\smpage{3}
\smpage{4}
\smpage{5}
\smpage{6}
\smpage{7}
\smpage{8}
\smpage{9}
\smpage{10}
\smpage{11}
\smpage{12}
\smpage{13}
\smpage{14}
\smpage{15}
\smpage{16}
\smpage{17}
\smpage{18}
\smpage{19}
\smpage{20}
\smpage{21}
\includepdf[pages={22}]{SM.pdf}


\begin{thebibliography}{99}

\bibitem{kravchenko1990evidence}
S. V. Kravchenko, D. A. Rinberg, S. G. Semenchinsky, and V. M. Pudalov,
Evidence for the influence of electron-electron interaction on the chemical potential of the two-dimensional electron gas,
\href{https://doi.org/10.1103/PhysRevB.42.3741}{Phys. Rev. B \textbf{42}, 3741 (1990)}.

\bibitem{smith1985direct}
T. P. Smith, B. B. Goldberg, P. J. Stiles, and M. Heiblum,
Direct measurement of the density of states of a two-dimensional electron gas,
\href{https://doi.org/10.1103/PhysRevB.32.2696}{Phys. Rev. B \textbf{32}, 2696 (1985)}.

\bibitem{Eisenstein1992PRL}
J. P. Eisenstein, L. N. Pfeiffer, and K. W. West,
Negative compressibility of interacting two-dimensional electron and quasiparticle gases,
\href{https://doi.org/10.1103/PhysRevLett.68.674}{Phys. Rev. Lett. \textbf{68}, 674 (1992)}.

\bibitem{eisenstein1994compressibility}
J. P. Eisenstein, L. N. Pfeiffer, and K. W. West,
Compressibility of the two-dimensional electron gas: Measurements of the zero-field exchange energy and fractional quantum Hall gap,
\href{https://doi.org/10.1103/PhysRevB.50.1760}{Phys. Rev. B \textbf{50}, 1760 (1994)}.

\bibitem{ponomarenko2010density}
L. A. Ponomarenko, R. Yang, R. V. Gorbachev, P. Blake, A. S. Mayorov,
K. S. Novoselov, M. I. Katsnelson, and A. K. Geim,
Density of states and zero Landau level probed through capacitance of graphene,
\href{https://doi.org/10.1103/PhysRevLett.105.136801}{Phys. Rev. Lett. \textbf{105}, 136801 (2010)}.

\bibitem{yu2013interaction}
G. L. Yu, R. Jalil, B. Belle, A. S. Mayorov, P. Blake, F. Schedin,
S. V. Morozov, L. A. Ponomarenko, F. Chiappini, S. Wiedmann \textit{et al.},
Interaction phenomena in graphene seen through quantum capacitance,
\href{https://doi.org/10.1073/pnas.1300599110}{Proc. Natl. Acad. Sci. U.S.A. \textbf{110}, 3282 (2013)}.

\bibitem{martin2008observation}
J. Martin, N. Akerman, G. Ulbricht, T. Lohmann, J. H. Smet, K. von Klitzing,
and A. Yacoby,
Observation of electron-hole puddles in graphene using a scanning single-electron transistor,
\href{https://doi.org/10.1038/nphys781}{Nat. Phys. \textbf{4}, 144 (2008)}.

\bibitem{SYKIM2012PRL}
S. Kim, I. Jo, D. C. Dillen, D. A. Ferrer, B. Fallahazad,
Z. Yao, S. K. Banerjee, and E. Tutuc,
Direct measurement of the Fermi energy in graphene using a double-layer heterostructure,
\href{https://doi.org/10.1103/PhysRevLett.108.116404}{Phys. Rev. Lett. \textbf{108}, 116404 (2012)}.

\bibitem{lee2014chemical}
K. Lee, B. Fallahazad, J. Xue, D. C. Dillen, K. Kim,
T. Taniguchi, K. Watanabe, and E. Tutuc,
Chemical potential and quantum Hall ferromagnetism in bilayer graphene,
\href{https://doi.org/10.1126/science.1251003}{Science \textbf{345}, 58 (2014)}.

\bibitem{gustafsson2018Nature}
M. V. Gustafsson, M. Yankowitz, C. Forsythe, D. Rhodes,
K. Watanabe, T. Taniguchi, J. Hone, X. Zhu, and C. R. Dean,
Ambipolar Landau levels and strong band-selective carrier interactions in monolayer WSe$_2$,
\href{https://doi.org/10.1038/s41563-018-0036-2}{Nat. Mater. \textbf{17}, 411 (2018)}.

\bibitem{Shi2020Fractional}
Q. Shi, E.-M. Shih, M. V. Gustafsson, D. A. Rhodes, B. Kim,
K. Watanabe, T. Taniguchi, Z. Papi\'{c}, J. Hone, and C. R. Dean,
Odd- and even-denominator fractional quantum Hall states in monolayer WSe$_2$,
\href{https://doi.org/10.1038/s41565-020-0685-6}{Nat. Nanotechnol. \textbf{15}, 569 (2020)}.

\bibitem{Foutty2024Landau}
B. A. Foutty, V. Calvera, Z. Han, C. R. Kometter, S. Liu,
K. Watanabe, T. Taniguchi, J. C. Hone, S. A. Kivelson, and B. E. Feldman,
Anomalous Landau level gaps near magnetic transitions in monolayer WSe$_2$,
\href{https://doi.org/10.1103/PhysRevX.14.031018}{Phys. Rev. X \textbf{14}, 031018 (2024)}.

\bibitem{regan2020mott}
E. C. Regan, D. Wang, C. Jin, M. I. Bakti Utama, B. Gao, X. Wei,
S. Zhao, W. Zhao, Z. Zhang, K. Yumigeta \textit{et al.},
Mott and generalized Wigner crystal states in WSe$_2$/WS$_2$ moir\'{e} superlattices,
\href{https://doi.org/10.1038/s41586-020-2092-4}{Nature (London) \textbf{579}, 359 (2020)}.

\bibitem{Huang2025Meas}
X. Huang, Q. Wu, D. Chen, Z. Lian, M. Rashetnia, M. Blei,
T. Taniguchi, K. Watanabe, S. Tongay, S.-F. Shi, and Y.-T. Cui,
Measurements of correlated insulator gaps in a transition-metal dichalcogenide moir\'{e} superlattice,
\href{https://doi.org/10.1021/acs.nanolett.5c00795}{Nano Lett. \textbf{25}, 9214 (2025)}.

\bibitem{dultz2000thermodynamic}
S. C. Dultz and H. W. Jiang,
Thermodynamic signature of a two-dimensional metal-insulator transition,
\href{https://doi.org/10.1103/PhysRevLett.84.4689}{Phys. Rev. Lett. \textbf{84}, 4689 (2000)}.

\bibitem{ilani2000unexpected}
S. Ilani, A. Yacoby, D. Mahalu, and H. Shtrikman,
Unexpected behavior of the local compressibility near the $B=0$ metal-insulator transition,
\href{https://doi.org/10.1103/PhysRevLett.84.3133}{Phys. Rev. Lett. \textbf{84}, 3133 (2000)}.

\bibitem{shi_2002}
J. Shi and X. C. Xie,
Droplet state and the compressibility anomaly in dilute 2D electron systems,
\href{https://doi.org/10.1103/PhysRevLett.88.086401}{Phys. Rev. Lett. \textbf{88}, 086401 (2002)}.

\bibitem{Fogler2004Screening}
M. M. Fogler,
Nonlinear screening and percolative transition in a two-dimensional electron liquid,
\href{https://doi.org/10.1103/PhysRevB.69.121409}{Phys. Rev. B \textbf{69}, 121409(R) (2004)}.

\bibitem{movva2015high}
H. C. P. Movva, A. Rai, S. Kang, K. Kim, B. Fallahazad,
T. Taniguchi, K. Watanabe, E. Tutuc, and S. K. Banerjee,
High-mobility holes in dual-gated WSe$_2$ field-effect transistors,
\href{https://doi.org/10.1021/acsnano.5b04611}{ACS Nano \textbf{9}, 10402 (2015)}.

\bibitem{wang2022bulk}
Y. Wang, J. Herzog-Arbeitman, G. W. Burg, J. Zhu, K. Watanabe,
T. Taniguchi, A. H. MacDonald, B. A. Bernevig, and E. Tutuc,
Bulk and edge properties of twisted double bilayer graphene,
\href{https://doi.org/10.1038/s41567-021-01419-5}{Nat. Phys. \textbf{18}, 48 (2022)}.

\bibitem{SM}
See Supplemental Material at [URL will be inserted later].

\bibitem{guo2015chalcogen}
Y. Guo, D. Liu, and J. Robertson,
Chalcogen vacancies in monolayer transition metal dichalcogenides and Fermi level pinning at contacts,
\href{https://doi.org/10.1063/1.4919524}{Appl. Phys. Lett. \textbf{106}, 173106 (2015)}.

\bibitem{khalid2024deep}
S. Khalid, B. Medasani, J. L. Lyons, D. Wickramaratne, and A. Janotti,
The deep-acceptor nature of the chalcogen vacancies in 2D transition-metal dichalcogenides,
\href{https://doi.org/10.1088/2053-1583/ad2108}{2D Mater. \textbf{11}, 021001 (2024)}.

\bibitem{qiu2022first}
C. Qiu, C. Zhang, S. Geng, F. Wang, and H.-X. Deng,
First-principles study of the origin of the distinct conductivity type of monolayer MoSe$_2$ and WSe$_2$,
\href{https://doi.org/10.1021/acs.jpcc.2c05131}{J. Phys. Chem. C \textbf{126}, 16539 (2022)}.

\bibitem{GiulianiVignale}
G. F. Giuliani and G. Vignale,
\href{https://doi.org/10.1017/CBO9780511619915}{\textit{Quantum Theory of the Electron Liquid}
(Cambridge University Press, Cambridge, England, 2005)}.

\bibitem{fallahazad2016shubnikov}
B. Fallahazad, H. C. P. Movva, K. Kim, S. Larentis,
T. Taniguchi, K. Watanabe, S. K. Banerjee, and E. Tutuc,
Shubnikov--de Haas oscillations of high-mobility holes in monolayer and bilayer WSe$_2$: Landau level degeneracy, effective mass, and negative compressibility,
\href{https://doi.org/10.1103/PhysRevLett.116.086601}{Phys. Rev. Lett. \textbf{116}, 086601 (2016)}.

\bibitem{chang2014ballistic}
J. Chang, L. F. Register, and S. K. Banerjee,
Ballistic performance comparison of monolayer transition metal dichalcogenide $MX_2$ ($M$ = Mo, W; $X$ = S, Se, Te) metal-oxide-semiconductor field effect transistors,
\href{https://doi.org/10.1063/1.4866872}{J. Appl. Phys. \textbf{115}, 084506 (2014)}.

\bibitem{tanatar_2007}
B. Tanatar, A. L. Suba\c{s}{\i}, K. Esfarjani, and S. M. Fazeli,
Ground-state energy and compressibility of a disordered two-dimensional electron gas,
\href{https://doi.org/10.1142/S0217979207043531}{Int. J. Mod. Phys. B \textbf{21}, 2134 (2007)}.

\bibitem{wang_1995}
Y. Wang, J. Wang, H. Guo, and E. Zaremba,
Many-electron effects on ballistic transport,
\href{https://doi.org/10.1103/PhysRevB.52.2738}{Phys. Rev. B \textbf{52}, 2738 (1995)}.

\bibitem{attaccalite2002}
C. Attaccalite, S. Moroni, P. Gori-Giorgi, and G. B. Bachelet,
Correlation energy and spin polarization in the 2D electron gas,
\href{https://doi.org/10.1103/PhysRevLett.88.256601}{Phys. Rev. Lett. \textbf{88}, 256601 (2002)}.

\bibitem{Kim2015}
K. Kim, S. Larentis, B. Fallahazad, K. Lee, J. Xue, D. C. Dillen,
C. M. Corbet, and E. Tutuc,
Band alignment in WSe$_2$--graphene heterostructures,
\href{https://doi.org/10.1021/acsnano.5b01114}{ACS Nano \textbf{9}, 4527 (2015)}.

\bibitem{Beal1976}
A. R. Beal, W. Y. Liang, and H. P. Hughes,
Kramers-Kronig analysis of the reflectivity spectra of 3$R$-WS$_2$ and 2$H$-WSe$_2$,
\href{https://doi.org/10.1088/0022-3719/9/12/027}{J. Phys. C \textbf{9}, 2449 (1976)}.

\bibitem{rytova1967}
N. S. Rytova,
Screened potential of a point charge in a thin film,
\href{https://doi.org/10.48550/arXiv.1806.00976}{Moscow Univ. Phys. Bull. \textbf{3}, 30 (1967)}.

\bibitem{keldysh1979}
L. V. Keldysh,
Coulomb interaction in thin semiconductor and semimetal films,
\href{http://jetpletters.ru/ps/1458/article_22207.pdf}{JETP Lett. \textbf{29}, 658 (1979)}.

\bibitem{Berkelbach2013}
T. C. Berkelbach, M. S. Hybertsen, and D. R. Reichman,
Theory of neutral and charged excitons in monolayer transition metal dichalcogenides,
\href{https://doi.org/10.1103/PhysRevB.88.045318}{Phys. Rev. B \textbf{88}, 045318 (2013)}.

\bibitem{footnote_a_eff}
The expression of the dimensionless parameter $a_{\rm eff}$ can be obtained starting from the per-particle exchange and correlation energy functional $\varepsilon_{\rm xc}^\prime(r_s)$ by computing: $a_{\rm eff} = (r_s^2/3) (\varepsilon_{\rm xc}^\prime - r_s \varepsilon_{\rm xc}'')$, where the prime indicates the derivative $d/dr_s$ and $\varepsilon_{\rm xc}$ is expressed in Ry$^*$.

\bibitem{footnote_n_kappa}
Writing the definition of $n_\kappa$ in terms of a Wigner-Seitz radius $n_\kappa=1/(\pi r_\kappa^2a_{\rm B}^{*2})=9a_{\rm eff}^2/(64\pi a_{\rm B}^{*2})$, we can solve self-consistently with $a_{\rm eff}(r_s)$ evaluated at $r_\kappa=8/(3a_{\rm eff})$, giving $r_\kappa\simeq2.03$. Converting to physical units, we find the values reported in the text for valence and conduction band.

\end{thebibliography}
\end{document}